\documentclass[12pt]{article}
\pdfoutput=1

\usepackage{enumerate}
\usepackage[bottom]{footmisc}
\usepackage[T1]{fontenc}
\usepackage[utf8]{inputenc}
\usepackage[english]{babel}
\usepackage{csquotes}
\usepackage{tikz-feynman}
\usepackage{simpler-wick}
\tikzfeynmanset{compat=1.1.0}
\graphicspath{{img/}}

\usepackage{nccmath}
\usepackage{mathrsfs}
\usepackage{dsfont}
\usepackage{bbold}
\usepackage[mathscr]{euscript}
\usepackage{color}
\definecolor{forestgreen}{rgb}{0.0,0.27,0.13}
\usepackage{amsthm}
\usepackage{psfrag}
\usepackage[toc,page]{appendix}
\usepackage{graphicx}
\usepackage{url}
\usepackage{bbm}
\usepackage{comment}
\usepackage{amsmath}
\usepackage{amssymb}
\usepackage{gensymb}
\usepackage{float}
\usepackage{caption}
\usepackage{subcaption}
\usepackage{empheq} 
\usepackage{multirow,bigdelim}
\usepackage{makecell}
\usepackage{chngcntr}
\usepackage[backend=biber,sorting=none,style=numeric-comp,doi=false]{biblatex}
\usepackage[hyperfootnotes=false]{hyperref}
\renewbibmacro*{in:}{%
  \ifentrytype{article}{}{%
    \printtext{\bibstring{in}\intitlepunct}%
  }%
}

\counterwithin{equation}{section}

\newcommand{\be}{\begin{equation}}
\newcommand{\ee}{\end{equation}}

\newcommand{\bseq}{\begin{subequations}}
\newcommand{\eseq}{\end{subequations}}

\newcommand{\cA}{{\cal A}}
\newcommand{\al}{\alpha}

\newcommand{\p}{\partial}

\newcommand{\jr}[1]{{\it
    \color[rgb]{0.000000,0.500000,0.00000}\textbf{jr:#1}}}

\newcommand{\Dzero}{\mathbb{D}^{(0)}}
\newcommand{\Done}{\mathbb{D}^{(1)}}

\begin{document}
\begin{titlepage}

\title{{\bf Quantum Lifshitz--Yang--Mills Theory} }
\author{A.\,O. Barvinsky$^{a,b}$\footnote{barvin@td.lpi.ru}, \, A.\,V. Kurov$^{a,b}$\footnote{kurov@td.lpi.ru}, \, J.\,I. Radkovski$^{c,d,e}$\footnote{j.radkovski@nbi.ku.dk},  \, S.\,M. Sibiryakov$^{d,e}$\footnote{ssibiryakov@perimeterinstitute.ca}~\\[2mm]
{\small\it $^a$Theory Department, Lebedev Physics Institute, Leninsky Prospect 53, Moscow 117924, Russia}\\ 
{\small \it  $^b$Institute for Theoretical and Mathematical Physics,}\\
{\small \it Moscow State University, Leninskie Gory, GSP-1, Moscow, 119991, Russia}\\
{\small\it $^c$Center of Gravity, Niels Bohr Institute, Blegdamsvej 17, 2100 Copenhagen, Denmark}\\ 
{\small\it $^d$Department of Physics and Astronomy, McMaster University,}\\
{\small \it 1280 Main St W, Hamilton, ON L8S 4M1, Canada}\\ 
{\small\it $^e$Perimeter Institute for Theoretical Physics, 31 Caroline St N,  Waterloo, ON N2L 2Y5, Canada}
}

\date{}

\maketitle

\begin{abstract}
We investigate the renormalization group flow generated by marginal operators in five-dimensional Yang--Mills theory with anisotropic scaling of dynamical critical exponent $z=2$.
At the detailed-balance point the theory is related, via Parisi--Wu stochastic quantization, to relativistic Yang--Mills theory in four spacetime dimensions.
Using the background field method together with heat kernel techniques, we derive the $\beta$-functions of all marginal coupling constants of the theory.
We find three asymptotically free ultraviolet fixed points: two are UV-attractive in the reduced flow and provide generic perturbative UV completions, while the detailed-balance fixed point is UV-unstable.  In the infrared, the detailed-balance direction becomes attractive but lies at strong coupling.
\end{abstract} 

\thispagestyle{empty}
\end{titlepage}
\date{}

\maketitle

\tableofcontents

\section{Introduction}

The Renormalization Group (RG) is the basic organizing principle of quantum field theory. It provides the description of a given theory at different scales by a flow in the space of couplings. Fixed points and the trajectories connecting them encode possible ultraviolet (UV) completions, infrared (IR)
limits, universality classes, and emergent symmetries \cite{Cardy:1996scaling,ZinnJustin:2021qft,Gukov:2016bifurcations}.
In Lorentz-invariant unitary field theories, the RG flow is strongly constrained, for instance by monotonicity theorems, such as the Zamolodchikov's two-dimensional $c$-theorem \cite{Zamolodchikov:1986ctheorem}, the four-dimensional $a$-theorem \cite{Komargodski:2011vj,Luty:2012ww}, and the three-dimensional $F$-theorem \cite{Casini:2012ftheorem,Casini:2015mutual}. Beyond four spacetime dimensions, monotonicity has been established for classes of holographic RG flows \cite{Myers:2011holographic, Fluder:2021ftheorem}, but a general field-theoretic proof remains open. For Lorentz-violating theories the analogous general restrictions are much less developed. Explicit renormalizable models with calculable RG flows provide a way to study which fixed points and trajectories are possible in this broader setting. 

A natural class of such models is provided by theories with Lifshitz scaling. At short distances these theories abandon Lorentz invariance and scale time and space anisotropically,
\be
\label{zscaling}
t \to b^{-z} t, \quad x^i \to b^{-1} x^i, \quad i=1,\dots, d,
\ee
with dynamical critical exponent $z>1$. The higher spatial derivatives allowed by this scaling improve the UV behavior of propagators and can make the theory power-counting renormalizable, while keeping the equations of motion second order in time avoids the Ostrogradsky instability associated with higher time derivatives. Perturbative studies of Lifshitz field theories have addressed renormalizability and the possible
emergence of Lorentz invariance at long distances \cite{Anselmi:2007ri,Iengo:2009ix,Dhar:2009dx,Kikuchi:2011gg,Bednik:2013nxa,Kharuk:2015wga}.

Lifshitz-type theories arise in several concrete physical settings. In condensed matter, anisotropic spatial scaling occurs at classical Lifshitz points \cite{Chaikin:1995principles, Cardy:1996scaling} and quantum critical points \cite{Sachdev:2011cs}. The quantum Lifshitz model \cite{Ardonne:2003wa} is the simplest $z=2$ example. It is a multicritical point, and the perturbative RG flow generated by relevant and marginal deformations of it has been studied in \cite{Hsu:2012gq}. Holographic models provide strongly coupled examples of Lifshitz fixed points and flows connecting them to relativistic theories \cite{Kachru:2008yh,Braviner:2011kz,Kiritsis:2012ta,Baggioli:2024lifshitzflows}. In gravity, Ho\v rava proposed anisotropic scaling as a way to obtain a power-counting renormalizable UV completion \cite{Horava:2009uw}. In particular, the beta functions and RG trajectories of projectable Ho\v rava
gravity have been worked out in $(3+1)$ dimensions
\cite{towards,Barvinsky:2021ubv,Barvinsky:2023af,Barvinsky:2024svc}.
At some of its fixed points, the stability matrix has complex-conjugate eigenvalues \cite{Barvinsky:2024svc}. This raises the question of whether this is consistent with the unitarity of the theory, and if such a phenomenon can also occur in simpler Lifshitz gauge theories.

Higher-dimensional theories have been widely discussed in physics literature, both in phenomenological context, and in string theory constructions.
Ordinary Lorentz-invariant gauge theories in five dimensions are nonrenormalizable by power counting, but anisotropic $z=2$ scaling changes this conclusion. In this spirit, Iengo, Russo and Serone proposed Lifshitz scaling as a UV improvement of five-dimensional quantum electrodynamics \cite{Iengo:2009ix,Iengo:2010xg}.
Related five-dimensional non-Lorentzian gauge theories also appear in the context of String Theory in the discussions of null reductions and M5-brane-inspired constructions \cite{Lambert:2020scy,Lambert:2020nct,Lambert:2022ztz}.  
In the context of Parisi-Wu stochastic quantization \cite{Parisi:1980ys} five-dimensional theory with $z=2$ scaling is related to four-dimensional relativistic Yang-Mills theory upon imposition of the detailed balance condition. Moreover, RG flows of the theories coincide \cite{Zinn-Justin:1986nph}.

In this paper we study the RG flow of pure five-dimensional Yang--Mills theory with $z=2$ Lifshitz scaling, the non-Abelian extension of the Iengo--Serone model \cite{Iengo:2009ix,Iengo:2010xg}. We consider the most general parity-even marginal deformation of the quantum-critical Yang--Mills theory. At detailed balance the theory was studied by Ho\v rava \cite{Horava:2008jf}. The detailed-balance theory is known to be asymptotically free \cite{Horava:2008jf}. A lattice formulation and its phase structure were studied in~\cite{Kanazawa:2014fla}. Matter couplings and possible symmetry enhancement along RG flows were considered in~\cite{Lambert:2022ztz}. These works did not determine the one-loop flow of the most general parity-even marginal potential of the pure non-Abelian theory. We derive the complete one-loop RG flow. Here we do not study the brane-world phenomenological (or string-theoretic) implications of our work. Still we discuss the connection of the model to the stochastically quantized four-dimensional Euclidean Yang-Mills theory. \footnote{Recent proofs of the equivalence between path-integral and stochastic quantization for scalar Euclidean field theories are given in \cite{Benedetti:2026uwq}.} At the detailed-balance point the Lifshitz potential is the square of the
four-dimensional Euclidean Yang--Mills equations of motion. The four spatial
directions then carry the usual Euclidean Yang--Mills theory, while the
Lifshitz time is identified with the Parisi--Wu stochastic time
\cite{Parisi:1980ys,Damgaard:1987rr}. In this limit the five-dimensional
model is the stochastic quantization of four-dimensional Yang--Mills theory,
and the one-loop running of the kinetic Yang--Mills coupling is known to
reproduce the four-dimensional Yang--Mills beta function
\cite{Zinn-Justin:1986nph,Zwanziger:1981ri,Namiki:1992wf,Bern:1986jj,Okano:1986vr}. 
Away from detailed balance, the spatial potential contains an independent interaction and is no longer fixed by the square of the four-dimensional Yang--Mills equations. The RG flow then determines whether the detailed-balance relation is preserved and whether nearby theories approach it or move away from it.

The computation of the RG flow requires finding the divergent part of the effective action. At the one-loop order, the task reduces to computation of the determinant of the wave operator in a background field \cite{DeWitt,Abbott:1981ke}. The most efficient way to do it is provided by the heat-kernel technique \cite{Scholarpedia}. However, the wave operator in the Lifshitz YM theory is of a novel type: it is second order in time, fourth order in space
and non-minimal, i.e. its highest-order derivatives do not combine into powers of a Laplacian.
The standard heat-kernel expansion
for Laplace-type operators \cite{Schwinger,DeWitt,DeWitt:2003pm,PhysRep,twoloop,Scholarpedia,Gilkey-Seeley,Avramidi,Vassilevich} does not apply directly. We evaluate the
determinants by two complementary methods. In the first method one expands the heat kernel in the background fields using a Dyson series and uses differential projectors to separate the sectors of quadratic fluctuations. In the second approach one reduces the frequency integral to the trace of a spatial square-root operator; its perturbative computation involves a series of operator equations of Sylvester type and the result is represented in the form of known {\it universal functional traces} \cite{Barvinsky:1985an}. The agreement of the two calculations is an independent check of the counterterms. We also verify that the result is gauge independent.

The paper is organized as follows. In Sec.~\ref{sec:formulation} we
formulate the theory through the classical action, quantize it using the
background field formalism, and set up the one-loop effective action. In
Sec.~\ref{sec:beta-functions} we derive the complete set of
$\beta$-functions and construct the RG flows. We conclude in
Sec.~\ref{sec:conclusions} with discussion and outlook. Appendix~\ref{app:quadratic-action} derives the quadratic fluctuation operator, Appendix~\ref{app:dyson} gives the details of the Dyson heat-kernel
calculation, Appendix~\ref{app:sylvester} presents the Sylvester square-root
method and Appendix~\ref{app:beta-solutions} presents analytic solutions of the RG flow.

\section{Anisotropic Yang-Mills theory}
\label{sec:formulation}
In this section we set up the notation and formulate the action principle for the theory. We quantize it in the background field gauge \cite{DeWitt, Abbott:1981ke, DeWitt:2003pm}. We then derive the complete divergent part of the one-loop quantum effective action by integrating out the quantum fluctuations around the background.
\subsection{Formulation}
We consider a gauge theory with a symmetry group $G$ in $4+1$ dimensions with coordinates $(t,x^i)$. The group is assumed to be compact, to yield a positively-definite quadratic form and correspondingly a well-defined kinetic term. We further assume the group to be simple, to limit the number of coupling constants. Under the infinitesimal action of $G$ with gauge parameter $\epsilon^a$ the temporal $A^a_0$ and spatial $A^a_i$ components of the gauge fields transform as
\be
\label{eq:gaugetransf}
\delta_\epsilon A_0^a = \dot{\epsilon}^a +  f^{abc} A_0^b \epsilon^c 
= D_0 \epsilon^a \,, \qquad \delta_\epsilon A_i^a 
= \p_i \epsilon^a +  f^{abc} A_i^b \epsilon^c 
= D_i \epsilon^a \, ,
\ee
where $f^{abc}$ are the structure constants; raising indices with the positive-definite invariant quadratic form of the compact group makes them totally antisymmetric.

We consider the action symmetric under the $z=2$ anisotropic (Lifshitz) scaling \eqref{zscaling} at the classical level. This scaling determines the classical dimensions of the field components:
\begin{equation}
    {\rm dim}\, A^a_0 = 2\,, \quad {\rm dim}\, A^a_i = 1 \, .
\end{equation}
Throughout the paper we work in the Euclidean time,
\[
    \tau=it \, , \quad A^a_{0E}=-i A^a_0 \, ,
\]
and in what follows drop the Euclidean label $E$ and use $D_0\equiv D_\tau$. Assuming parity invariance, the Euclidean action containing the independent gauge-invariant operators marginal with respect to Lifshitz scaling is
\be\label{lag}
S = \frac1{g^2} \int d\tau\,d^4x \left( \frac12 F^a_{i0}F^a_{i0}  + \frac{\lambda}{2} D_i F^a_{ik}\, D_j F^a_{jk}
+  \frac{\kappa}{3}\, f^{abc} F^a_{ij}F^b_{jk}F^c_{ki}\right)\, ,
\ee
where gauge field stress tensor and covariant derivative are defined in a standard way:
\begin{align}\label{F0iFij}
F^a_{0i} &=\p_\tau A^a_i - \p_i A^a_0 +  f^{abc} A^b_0 A^c_i  \, ,  \nonumber \\
F^a_{ij} &=\p_i A^a_j - \p_j A^a_i +  f^{abc} A^b_i A^c_j  \,, \quad
  D_i F^a_{jk}= \p_i F^a_{jk} +  f^{abc} A^b_i F^c_{jk} \, .
\end{align}
Note that this action does \textit{not} have a Gallilean boost symmetry: \footnote{This is induced by $x^i \rightarrow x^i + v^t t$, from which one gets \eqref{eq:boost} using the invariance of $A_\mu d x^{\mu}$.}
\begin{equation} \label{eq:boost}
    A^a_0 \rightarrow A_0^a + v^i A_i^a \, .
\end{equation}
The first term in the action (\ref{lag}) contains time derivatives of $A_i^a$ and thus is identified as the kinetic term for the gauge fields. The other two terms contain only spatial derivatives and we refer to them as the ``potential''.  The couplings $g$, $\lambda$ and $\kappa$ parametrize interactions.\footnote{All these coupling are ``essential'' in Weinberg's sense: they are defined for on-shell gauge-field configurations~\cite{Weinberg:1979AS}.} 
A Lagrangian similar to the potential term in eq.~(\ref{lag}) was considered in \cite{Casarin:2019aqw} in the context of Lorentz invariant higher-derivative Yang--Mills theories \cite{Casarin:2019aqw} (see also \cite{Ivanov:2005qf,Ivanov:2005kz,Bossard:2015dva,Buchbinder:2020tnc,Buchbinder:2020ovf,Buchbinder:2025aac,Buchbinder:2026aub}). 
The model (\ref{lag}) was used for the study of scattering amplitudes in theories with Lifshitz scaling in~\cite{Radkovski:2023cew}. 

The Lagrangian (\ref{lag}) contains all inequivalent parity-even marginal operators. To show this, we note that other possible operators are reduced to those written by integration by parts. Indeed, the one other natural spatial-gradient invariant can be traded for the two potential terms already present in \eqref{lag}:
\be\label{3Frelation}
\begin{split}
\frac12 D_i F^a_{jk} D_i F^a_{jk} =D_i F^a_{ij} D_k F^a_{kj} 
-f^{abc} F^a_{ij} F^b_{jk} F^c_{ki}
- \p_j (F^a_{ik}D_i F^a_{kj} - F^a_{ij} D_k F^a_{ki}) \, .
\end{split}
\ee
Similarly, a mixed temporal-spatial operator allowed by the symmetries represents a total derivative due to the Bianchi identity \cite{Lambert:2022ztz},
\be
F^a_{0j}D_i F^a_{ij} = \p_j (F^a_{0i} F^a_{ji}) - \frac14\p_\tau(F^a_{ij} F^a_{ij}) \, .
\ee
The action (\ref{lag}) admits a unique relevant deformation by the operator
\be \label{eq:relevant}
F^a_{ij} F^a_{ij} \, .
\ee
Throughout this paper we use (spatial) dimensional regularization,
\begin{equation}
    d = 4 - \epsilon \, .
\end{equation}
In that regularization, the relevant term cannot be generated from marginal operators by the RG flow. However, on general grounds, one expects this term to be present from the start, and consequently control the low-energy regime of the theory. We will comment of the role of this term in the RG flow below in Sec.~\ref{sec:beta-functions}.

If one relaxes the assumption of the partity invariance, one can write parity-odd marginal operators
\begin{equation} \label{eq:FdualFF}
 D_m \widetilde{F}^a_{ij}\,
D_m F^a_{ij}, \quad f^{abc} \widetilde{F}^a_{ij} F^b_{ik} F^c_{jk} \, \quad f^{abc} \widetilde F^a_{ij}\widetilde F^b_{jk} \widetilde F^c_{ki},
\end{equation}
where
\be
\widetilde F^a_{ij}
= \frac{1}{2} \epsilon_{ijkl} F^a_{kl} \, .
\ee
These operators are not independent. First two operators equal each other up to a total derivative
\be
D_m^a \widetilde{F}_{ij} D_m F^a_{ij}
= -2 f^{abc} \widetilde F^a_{ij} F^b_{jk} F^c_{ki}
+ 2 \partial_i \left( F^a_{mj} (D_m \widetilde F_{ij})^a \right) \, ,
\ee
while the second and the third operator are simply the same:
\be
f^{abc} \widetilde F^a_{ij}\widetilde F^b_{jk} \widetilde F^c_{ki} = f^{abc} \widetilde F^a_{ij}F^b_{jk}  F^c_{ki} \, .
\ee
Other possible marginal parity-odd operator is zero due to Bianchi identities
\be
 \frac12 F^a_{0i} D_j \widetilde{F}^a_{ij} = 0. 
\ee
Five-dimensional Chern-Simons term is parity-odd and  marginal due to the Lifshitz scaling~\eqref{zscaling}. It has the form
\be
\epsilon^{\mu\nu\rho\sigma\lambda}
{\rm Tr}\left(\frac14 A_\mu F_{\nu\rho}F_{\sigma\lambda}-\frac14 A_\mu A_\nu A_\rho F_{\sigma\lambda}+\frac1{10}A_\mu A_\nu A_\rho A_\sigma A_\lambda
\right) \, ,
\ee
where $\mu,\nu,\dots = 0,1,2,3,4$. 
The only possible relevant parity-odd operator $ F^a_{ij} \widetilde{F}^a_{ij}$ is a total derivative.  We do not consider parity-odd operators in this work.

To make distinction between temporal and spatial components explicit, in what follows we will denote the temporal component of the gauge field with a calligraphic letter,
\begin{equation}
    \mathcal{A}^a = A_0^a \, .
\end{equation}
At $\kappa=0$ the potential in \eqref{lag} is of the ``detailed-balance'' form: it is the square of the equations of motion of four-dimensional Euclidean Yang--Mills theory for the field $A_i^a$. This is the structure that appears in stochastic quantization of the four-dimensional Yang--Mills theory \cite{Parisi:1980ys,Damgaard:1987rr,Zinn-Justin:1986nph,Zwanziger:1981ri}. From this point of view, $\mathcal{A}^a$ is the connection along stochastic time: it covariantizes the Langevin-time derivative and implements time-dependent gauge transformations of $A^a_i$.  The stochastic quantization framework implies that the detailed-balance condition 
\be
\label{DB}
\kappa=0
\ee
is invariant under the RG flow and the running of the couplings $g$ and $\lambda$ is related to the known running of the four-dimensional Yang--Mills coupling \cite{Zinn-Justin:1986nph, Namiki:1992wf,Bern:1986jj,Okano:1986vr,Horava:2008jf}.
 Below we compute the full one-loop flow of the general Lifshitz potential, including the terms generated by the independent coupling $\kappa$ and verify explicitly the invariance of the detailed-balance condition (\ref{DB}).
\subsection{Background field quantization}

To compute the effective action, we use the background field method. The fields are split into the background and fluctuations,
\be\label{bgfields}
\cA^a = \bar{\mathcal{A}}^a + b^a, \quad A^a_i = \bar{A}^a_i  + a^a_i.
\ee
We will get the one-loop effective action for ${\cal A}^a$ and $A_i^a$ by integrating out the fluctuations $b^a$ and $a_i^a$ at the Gaussian level.
All covariant derivatives and field strengths in this subsection are built from the background fields and are denoted with overbars. We fix the gauge by adding the background-covariant term,
\be
\label{eq:gaugefix}
S_{gf} = \frac{1}{2g^2} \int d\tau\, d^4x\, H^a O^{-1}_{ab} H^b\,,
\ee
where the gauge-fixing function $H^a$ and the operator $O^{-1}_{ab}$ read:
\be
H^a = \bar D_\tau b^a + \xi (-\bar D^2) \bar D_i a^a_i \, , \quad O^{-1}_{ab}  = \frac{\sigma\delta_{ab}}{(-\bar D^2)} \, .
\ee
Here $\bar D^2=\bar D_i\bar D_i$. The gauge fixing \eqref{eq:gaugefix} is devised to preserve the anisotropic scaling~\cite{Barvinsky:2015kil, Radkovski:2023cew}.
To have the same dimension with the respect to anisotropic scaling \eqref{zscaling}, the term with a time derivative of $b^a$ in 
the gauge-fixing function $H^a$ must be accompanied by a term with the third spatial derivative of $a_i^a$. 
In the following we set $\sigma=1/\xi$. This choice removes the kinematic mixing between $b^a$ and $a_i^a$ in the quadratic action.

Including the Faddeev--Popov ghosts, the complete gauge-fixed action expanded to quadratic order in the fluctuations and ghosts reads,
\be\label{Sqquad}
\begin{aligned}
S^{(2)}=\frac1{g^2}\int d\tau\,d^4x\,\Big\{ &\frac12 a_i^a\left(-\delta_{ij}(\bar D_\tau^2)^{ab} +\mathbb{E}^{ab}_{ij}\right)a_j^b
+ \frac12 b^a\left(-\bar D^2 +\frac1{\xi}\bar D_\tau\frac1{\bar D^2}\bar D_\tau\right)^{ab} b^b
\\
&+2f^{abc}\bar{F}^a_{i0}a_i^b b^c
+2\bar{c}^{a}\left(-\bar D_\tau^2+\xi(\bar D^2)^2\right)^{ab}c^b
\Big\}\, .
\end{aligned}
\ee
Here $\mathbb{E}^{ab}_{ij}$ is the spatial fourth-order operator (see Appendix \ref{app:quadratic-action} for the derivation):
\be\label{eq:Eoperator}
\begin{split}
\mathbb{E}^{ab}_{ij} &=  \lambda  \delta_{ij}\delta^{ab}  (\bar D^2)^2  + (\xi -  \lambda) \delta^{ab}  \bar D_i \bar D_j \bar D^2\\   
&- 2 (2\lambda+\kappa)  f^{abc} \bar{F}^c_{ij} \bar D^2  +  3 \lambda  f^{abc} \bar{F}^c_{ik} \bar D_j \bar D_k\\
&+(\lambda - 4 \kappa + 2\xi) f^{abc} \bar{F}^c_{jk} \bar D_k \bar D_i
  + 2\kappa f^{acb} \delta_{ij}  \bar{F}^c_{kl} \bar D_k \bar D_l\\ 
  &+ 2(\lambda+2\kappa-\xi) f^{abc} ( \bar D_k \bar{F}^c_{kj} ) \bar D_i
  - 2(\lambda+\kappa) f^{abc} \delta_{ij} ( \bar D_k \bar{F}^c_{kl} ) \bar D_l\\ 
  &- 2\kappa f^{abc} (\bar D_k \bar{F}^c_{ij}) \bar D_k  + (\lambda + 2\xi) f^{abc} (\bar D_i \bar{F}^c_{jk}) \bar D_k\\
  &+ (2\kappa - \lambda  - 2\xi)f^{abd} f^{dce} \bar{F}^c_{ik}  \bar{F}^e_{jk}     +2( \lambda + \xi)  f^{acd} f^{bed} \bar{F}^c_{ik} \bar{F}^e_{jk}\\ 
  &+ (2 \lambda -\xi)  f^{abc}   (\bar D_i \bar D_k \bar{F}^c_{kj})   .
\end{split}
\ee
The non-locality in the form of the inverse spatial Laplacian in the $b^a$-sector in eq.~\eqref{Sqquad} deserves a comment. The gauge-fixing term \eqref{eq:gaugefix} can be traced back to the local BRST action with Nakanishi--Lautrup field~$B^a$,
\begin{equation}
\label{eq:Sgf-NL}
    S_{\text{gf}}^{(B)}
    =
    \frac{1}{g^2}\int d\tau\,d^4x\left(
    -B^a H^a-\frac{\xi}{2}B^a\bar D^2B^a\right) \, .
\end{equation}
Integrating out the field $B^a$ completes the square and gives both the inverse spatial Laplacian in $S_{\rm gf}$ and a non-local Gaussian determinant factor in
the one-loop measure introduced shortly in \eqref{eq:oneloop-measure}. The latter cancels any non-local contributions from the inverse Laplacian in the effective action, as we demonstrate below. 
\subsection{Quantum effective action}
We define the background-field effective action by
\begin{equation}
    \Gamma[\bar{\mathcal A},\bar A_i]
    =S[\bar{\mathcal A},\bar A_i]+\Delta\Gamma[\bar{\mathcal A},\bar A_i]+\ldots\, ,
\end{equation}
where $\Delta\Gamma$ is the one-loop correction and the ellipsis denotes higher-loop terms. It is obtained by performing the Gaussian integral over the gauge-field fluctuations and  ghosts. On a general background quadratic action can be written in the schematic form
\begin{equation} \label{eq:Dschematic}
    S^{(2)}=\int d\tau\,d^4x\,\left(\frac12 \Phi^A\mathbb{D}_{AB}\Phi^B+\bar{c}^{a}\mathbb{B}^{ab}c^b\right),
    \qquad \Phi^A=(a_i^a,b^a)\, ,
\end{equation}
where the bosonic quadratic form (with operator entries) $\mathbb{D}$ contains the non-local $b^a$-sector displayed in \eqref{Sqquad}. The Gaussian integral in \eqref{eq:Sgf-NL} produces the non-local determinant,
\begin{equation}
\label{eq:oneloop-measure}
    e^{-\Delta \Gamma[\bar{\mathcal A},\bar A_i]}
    =
    \sqrt{{\rm Det}\,\frac1{\xi(-\bar D^2)}}\,
    \int D\Phi\,Dc\,D\bar c\,
    \exp\left\{-S^{(2)}\right\}.
\end{equation}

The divergent part of the one-loop effective action is local and gauge invariant. To extract it we evaluate the Gaussian integral and recast the resulting determinants into functional traces using the well-known trace-ln formula 
$
    \ln \text{Det} = \text{Tr} \ln  .$
To capture the renormalization of the coupling $g$ from the kinetic part of the action it is sufficient to consider the background
on which $\bar{F}_{i0}^2$ structure is nonvanishing.
Therefore to compute renormalization of the kinetic part of the action we choose the static background with zero  spatial components of the  gauge field
\begin{equation}
\label{eq:bgkin-main}
    \bar{\mathcal A}^a=\bar{\mathcal A}^a(\mathbf{x})\, , \qquad \bar A_i^a=0\, .
\end{equation}
This choice simplifies the calculation because the spatial part of the stress tensor vanishes, $\bar F_{ij}^a=0$. On the other hand, the mixed temporal-spatial field strength is non-zero, $\bar F_{0i}^a\neq0$. With $\Delta=\partial_i\partial_i$ and $\bar D_\tau$ built from $\bar{\mathcal A}$ we have \footnote{We rescale the fields using
$(a^a_i,b^a)\rightarrow g(a^a_i,b^a)$ and
$(c^a,\bar c^a)\rightarrow (g/\sqrt{2})(c^a,\bar c^a)$.}
\begin{align}
\label{eq:Gammakinfluct}
    e^{-\Delta\Gamma[\bar{\mathcal A}(\mathbf{x})]}
    &=\sqrt{{\rm Det}\,\frac1{\xi(-\Delta)}}
    \int Da\,Db\,Dc\,D\bar c\,\exp\Bigg\{-\int d\tau\,d^4x\,\Bigg[
    \frac12 a_i^a\Big(-\delta_{ij}(\bar D_\tau^2)^{ab}
    +\lambda\delta^{ab}\delta_{ij}\Delta^2
    \nonumber\\
    &\qquad\qquad
    +(\xi-\lambda)\delta^{ab}\partial_i\partial_j\Delta\Big)a_j^b
    +\frac12 b^a\left(-\delta^{ab}\Delta
    +\frac1{\xi}(\bar D_\tau)^{ac}\frac1{\Delta}(\bar D_\tau)^{cb}\right)b^b
    \nonumber\\
    &\qquad\qquad
    +2f^{abc}\bar F^a_{i0}a_i^b b^c
    +2\bar c^{a}\left(-(\bar D_\tau^2)^{ab}
    +\xi\delta^{ab}\Delta^2\right)c^b
    \Bigg]\Bigg\}\, .
\end{align}
On the background \eqref{eq:bgkin-main}, the square-root prefactor
$\sqrt{\operatorname{Det}[\xi(-\Delta)]^{-1}}$ is independent of
$\bar{\mathcal A}^a$ and contributes only an additive constant to the effective
action, and so it does not affect the counterterms. As described in
Sec.~\ref{sec:Dyson}, it will be conevenient to introduce an auxiliary
adjoint scalar $\pi^a$ to localize the $b^a$-sector.~\footnote{This incidentally also cancels the aforementioned prefactor with the normalization of the
auxiliary Gaussian integral.} Let $\mathbb D$ denote the Hessian of the
resulting local bosonic quadratic action with respect to $(a_i^a,b^a,\pi^a)$,
evaluated at vanishing fluctuations. With
$\mathbb B = [-\bar D_\tau^2 + \xi\Delta^2] \delta_{ab}$ the ghost operator, Gaussian integration
gives 
\begin{equation}
\label{eq:kinetic-trlog}
    \Delta\Gamma[\bar{\mathcal{A}}(\mathbf{x})] = \frac{1}{2}\operatorname{Tr}\ln\mathbb D
       - \operatorname{Tr}\ln\mathbb B \, .
\end{equation}
We compute these traces further below in Sec. \ref{sec:Dyson} using ``Dyson" method: constructing the solution to the heat-kernel equation perturbatively in powers of background. The final result can then be used to find the $\beta$-function for the coupling~$g$. It is independent of $\kappa$ and coincides with the detailed-balance results of \cite{Okano:1986vr, Bern:1986jj}.

To extract the renormalization of the couplings $\lambda,\kappa$ from the potential part of the action it is sufficient to consider the background
on which operators from the potential part of the action are non-zero and can be distinctly separated. For this goal we choose general static background with zero temporal component of the gauge field,
\begin{equation}
\label{eq:bgpot-main}
    \bar{\mathcal A}^a=0\, , \qquad \bar A_i^a=\bar A_i^a(\mathbf{x})\, .
\end{equation}
Such background has distinct non-vanishing  spatial invariants $\bar D_i\bar F_{ik}^a\bar D_j\bar F_{jk}^a$ and $f^{abc}\bar F_{ij}^a\bar F_{jk}^b\bar F_{ki}^c$ and
zero kinetic part operator because $\bar{F}_{i0}=0$. Explicitly, we get
\begin{align}
\label{Gammafluct}
    e^{- \Delta \Gamma[\bar A_i(\mathbf{x})]} &= \sqrt{ {\rm Det} \, \frac{1}{\xi (-\bar D^2)} } \int D a Db D c  D \bar{c} \exp \Bigg\{ -\int d\tau  d^4 x\Bigg( \frac12 a^a_i \left(-\delta^{ab}\delta_{ij}\p_\tau^2 +\mathbb{E}^{ab}_{ij}\right) a^b_j \nonumber \\
    &+\frac12 b^{a} \frac{1}{\xi (-\bar D^2)} \Big(-\delta^{ab}\p_\tau^2 + \xi \delta^{ab} (\bar D^2)^2   \, \Big) b^{b} +  \bar{c}^{a} \Big(-\delta^{ab}\p_\tau^2 + \xi \delta^{ab} (\bar D^2)^2  \,  \Big) c^{b}  \Bigg) \Bigg\} \, .
\end{align}
The vanishing stress tensor $\bar{F}_{i0}$ implies two simplifications. First, the quadratic action \eqref{Gammafluct} is diagonal because there is no term mixing $a_i$ and $b$ as in the case of general background. Second, 
temporal and spatial derivatives commute because their commutator is proportional to the vanishing tensor $\bar{F}_{i0} $. As a result, the determinant of the non-local operator $(-\bar D^2)^{-1}$ cancels after integrating over the $b^a$ field.
Therefore the effective action can be written as the sum of the usual traces of logarithms in two decoupled sectors:   
\be
\label{eq:Trln}
\Delta \Gamma [\bar A_i(\mathbf{x})] = \frac12 {\rm Tr}\ln\left(-\delta^{ab}\delta_{ij}\p_\tau^2 +\mathbb{E}^{ab}_{ij}\right) - \frac12 {\rm Tr}\ln\left(- \delta^{ab}\p_\tau^2 + \xi\delta^{ab}(\bar D^2)^2\right) \, .
\ee
The operator $\mathbb{E}^{ab}_{ij}$ is non-minimal and fourth order in spatial derivatives, while the time derivative enters only quadratically. The usual covariant Schwinger--DeWitt or Gilkey--Seeley expansion for a Laplace-type operator \cite{Schwinger,DeWitt,DeWitt:2003pm,PhysRep,twoloop,Scholarpedia,Gilkey-Seeley,Avramidi,Vassilevich} is therefore not directly applicable. We use two complementary methods to compute the divergent part of these traces: the Dyson method and the Sylvester method, which applies to traces of the form \eqref{eq:Trln} by rewriting them as spatial square-root traces and evaluating the corresponding pseudo-differential heat-kernel expansion \cite{Barvinsky:2021ubv}. 

\subsection{Dyson Method}
\label{sec:Dyson}
This method follows Ref.~\cite{Blas2025}, with additional differential projectors that disentangle the contributions of different modes. It is a Dyson expansion of the heat kernel: one treats the background-dependent part of the fluctuation operator as an interaction and iterates the heat equation in powers of this interaction. This method operates with non-covariant expressions at the intermediate steps of the calculation, which at the end must be organized into gauge-invariant counterterms. This last step can be challenging in complicated gauge theories with multiple fields where the manifestly covariant approach along the lines of \cite{Barvinsky:2025jbw} may be preferable. On the other hand, the non-covariant Dyson method does not encounter any obstacles in the Lifshitz--Yang--Mills theory considered here and we adopt it due to its simplicity.

The method starts at the general formula \eqref{eq:Dschematic} before the Gaussian integration. One first resolves the non-locality in the $b^a$-sector by integrating in an auxiliary field $\pi^a$,
\begin{equation} \label{eq:piintegrating}
    \frac{1}{2\xi}D_0 b^a\frac{1}{D^2}D_0 b^a
    \quad \longrightarrow \quad
    -\frac{\xi}{2}\pi^aD^2\pi^a-\pi^aD_0 b^a\, .
\end{equation}
The field $\pi^a$ is akin to the Nakanishi-Lautrup field $B^a$ in \eqref{eq:Sgf-NL}, but is more convenient to use. Integrating it in conveniently cancels the factor in front of the path integral in Eq.~(\ref{eq:oneloop-measure}). The vector $\Phi^a$ from the general formula \eqref{eq:Dschematic} now includes the field $\pi^a$,
\begin{equation}
    \Phi^A=(a_i^a,b^a, \pi^a) \, ,
\end{equation}
and the quadratic form $\mathbb{D}_{AB}$ is now a $3\times 3$ matrix in the space of fields. Only then one performs the Gaussian integration and obtains \eqref{eq:kinetic-trlog}. The resulting logarithms are then evaluated by using the Schwinger parameterization of the trace and solving the corresponding heat equation perturbatively. For a static background one Fourier transforms the Euclidean time direction and writes
\begin{equation} \label{eq:TrLogD}
    {\rm Tr}\ln\mathbb{D}
    =
    -\int_0^\infty\frac{ds}{s}\int\frac{d\omega}{2\pi}\,
    {\rm Tr}_4\, e^{-s\mathbb{D}(i\omega,\partial_i;A)}\, .
\end{equation}
Here the functional trace ${\rm Tr}_4$ includes the spatial integral, the coincident limit of the kernel, and the trace over the discrete vector and color indices.
The operator $\mathbb{D}$ is decomposed into its ``free'', i.e. background-independent, and interaction parts,
\begin{equation}
\label{eq:Dexpansion}
    \mathbb{D}=\mathbb{D}^{(0)}+\mathbb{D}^{(1)}+\mathbb{D}^{(2)}+\dots\, ,
\end{equation}
where $\mathbb{D}^{(n)}$ contains $n$ powers of the background field. We define the matrix-valued heat kernel by
\begin{equation}
    K(s|\omega;\mathbf{x},\mathbf{x}')
    =
    e^{-s\mathbb{D}(i\omega,\partial_i;A)}
    \delta^{(4)}(\mathbf{x}-\mathbf{x}')\, ,
\end{equation}
with vector and color indices suppressed. Thus $K$ solves
\begin{equation}
    -\partial_sK=\mathbb{D}K\, ,\qquad
    K(s|\omega;\mathbf{x},\mathbf{x}')\big|_{s\rightarrow0}
    =\delta^{(4)}(\mathbf{x}-\mathbf{x}')\,\mathbb{1}\, ,
\end{equation}
where $\mathbb{1}$ is the unit matrix in the space of fields $(a_i^a, b^a, c^a, \bar{c}^a)$.
As in Eq. \eqref{eq:Dexpansion}, the notation
\begin{equation}
\label{eq:Kexpansion}
    K=K^{(0)}+K^{(1)}+K^{(2)}+\dots
\end{equation}
denotes the expansion in the number of background fields. After computing $K^{(n)}$, one sets $\mathbf{x}'=\mathbf{x}$, traces over the discrete indices, and integrates over $\mathbf{x}$ as part of ${\rm Tr}_4$. 
\paragraph{Kinetic term.} 
Let us first consider the renormalization of the kinetic term in the action. The linear term $K^{(1)}$ cannot contribute to the counterterm $F_{0i}^aF_{0i}^a$: on the background \eqref{eq:bgkin-main} it is odd in the background field $\mathcal A^a$ and gives no gauge-invariant local scalar after the coincident trace. The first relevant contribution is therefore $K^{(2)}$.
Let us describe schematically its computation; the details can be found in Appendix~\ref{app:dyson-kinetic}. It is sufficient to work at quadratic order in background fields. Solving perturbatively the heat-kernel equation we get,
\begin{align}
\label{eq:K2}
K^{(2)}(s|\omega;\mathbf{x},\mathbf{x}')
&=-\int_0^s ds'\,
e^{-(s-s')\mathbb{D}^{(0)}}\mathbb{D}^{(2)}
e^{-s'\mathbb{D}^{(0)}}\delta^{(4)}(\mathbf{x}-\mathbf{x}')\nonumber\\
&\quad+\int_0^s ds'\int_0^{s'}ds''\,
e^{-(s-s')\mathbb{D}^{(0)}}\mathbb{D}^{(1)}
e^{-(s'-s'')\mathbb{D}^{(0)}}\mathbb{D}^{(1)}
e^{-s''\mathbb{D}^{(0)}}\delta^{(4)}(\mathbf{x}-\mathbf{x}')\, .
\end{align}
On this background $A_i^a=0$, so $D_i=\partial_i$ and $\Delta=\partial_i\partial_i$. After the temporal Fourier transform the free part of the quadratic form has different engineering dimensions between the $a^a_i$ and the $(b^a,\pi^a)$ blocks. It is convenient to uniformize the dimensions and at the same time simplify the quadratic form. To that end, we multiply the operator from the right by the background-independent matrix
\begin{equation}
    \mathbb R=
    \begin{pmatrix}
        \delta_{ij} & 0 & 0 \\
        0 & -\xi\Delta & -i\omega \\
        0 & i\omega & -\Delta
    \end{pmatrix}\, ,
\end{equation}
with the color Kronecker delta suppressed. Since ${\rm Det}\,\mathbb R$ is background-independent, it does not affect the effective action. In the rest of this paragraph $\mathbb{D}$ denotes this product $\mathbb{D}\mathbb R$. Its free part can be written as
\begin{equation} \label{eq:Dzero}
    \mathbb{D}^{(0)}
    =
    \mathbb{d}_{\parallel}\times(\mathbb{1}-\mathbb{\Pi})
    +\mathbb{d}_{\perp}\times\mathbb{\Pi}\, ,
\end{equation}
with
\begin{equation} \label{eq:smallds}
    \mathbb{d}_{\parallel}=\omega^2+\xi\Delta^2\, ,
    \qquad
    \mathbb{d}_{\perp}=\omega^2+\lambda\Delta^2\, ,
\end{equation}
where unity matrix $\mathbb{1}$ and the projector $\mathbb{\Pi}$ are given in Eq.~\eqref{eq:oneandpi} in Appendix~\ref{app:dyson-kinetic}. The operator $\mathbb{\Pi}$ projects onto the transverse part of the spatial fluctuation $a_i^a$ and vanishes on the $b,\pi$ fields. Importantly, the lower-case $\mathbb{d}_{\parallel,\perp}$ symbols stand for the scalar differential operators with the matrix structure relegated to $\mathbb{1}$ and $\mathbb{\Pi}$. From \eqref{eq:Dzero} we immediately obtain
\begin{equation}
\label{decomposition}
    e^{-s\mathbb{D}^{(0)}}
    =
    e^{-s\mathbb{d}_{\parallel}}(\mathbb{1}-\mathbb{\Pi})
    +e^{-s\mathbb{d}_{\perp}}\mathbb{\Pi}\, .
\end{equation}
Expressions for $\mathbb{D}^{(1)}$ and $\mathbb{D}^{(2)}$ are given in Appendix~\ref{app:dyson-kinetic}. We note that the second-order operator $\mathbb{D}^{(2)}$ contains the background gauge fields without derivatives. Due to the decomposition (\ref{decomposition}), the Dyson series splits into separate contributions of the transverse and longitudinal sectors. The first trace in \eqref{eq:kinetic-trlog} then produces two terms in \eqref{eq:K2} and, at the end of the line, gives two contributions to the effective action,
\begin{equation}
    \Delta \Gamma \Big|_{\rm fields} = \Delta \Gamma^{(2)} + \Delta\Gamma^{(1,1)} \, .
\end{equation}
Due to the cyclic property of the trace, the term $\Delta \Gamma^{(2)}$ containing the operator $\mathbb{D}^{(2)}$ does not generate any commutators of $\mathbb{D}^{(2)}$ with $\mathbb{D}^{(0)}$, and hence does not bring any terms with the derivatives of the background. Such terms with just two fields and no derivatives cannot be part of any gauge invariant operator and hence must cancel in the divergent part of the effective action. We drop them out in our calculation. 

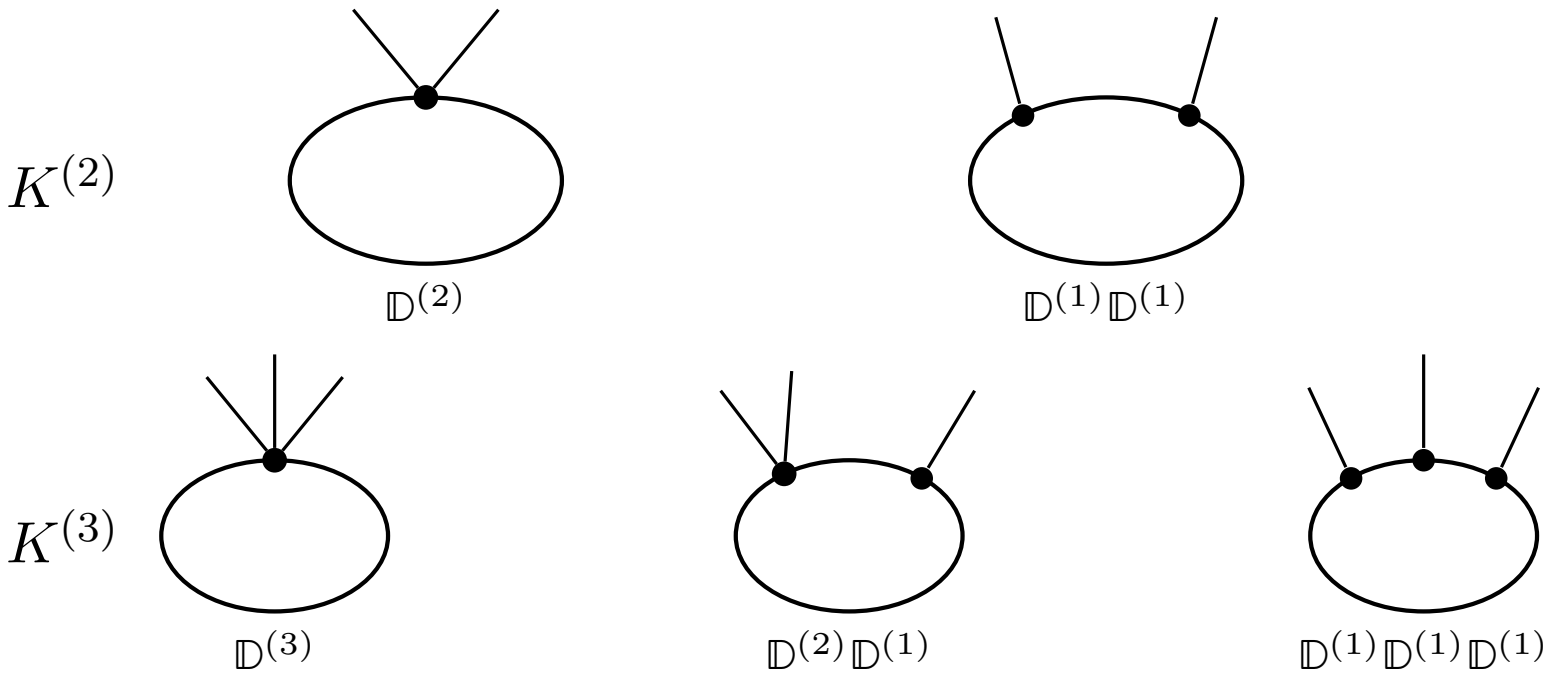
\begin{figure}[t]
\centering
\begingroup
\color{black}
\begin{tikzpicture}[
    x=1cm,
    y=1cm,
    every node/.style={font=\scriptsize, text=black},
    proper/.style={draw=black, line width=0.8pt},
    external/.style={draw=black, line width=0.6pt},
    vertex/.style={circle, fill=black, inner sep=1.5pt},
    multivertex/.style={circle, draw=black, fill=black, inner sep=1.5pt}
]
    \node[font=\small] at (-5.2,1.15) {$K^{(2)}$};

    \draw[proper] (-2.8,1.15) ellipse [x radius=0.9, y radius=0.55];
    \node[multivertex] (kTwoA) at (-2.8,1.70) {};
    \draw[external] (kTwoA) -- ++(-0.48,0.58);
    \draw[external] (kTwoA) -- ++(0.48,0.58);
    \node at (-2.8,0.35) {$\mathbb{D}^{(2)}$};

    \draw[proper] (1.7,1.15) ellipse [x radius=0.9, y radius=0.55];
    \node[vertex] (kTwoB1) at (1.15,1.58) {};
    \node[vertex] (kTwoB2) at (2.25,1.58) {};
    \draw[external] (kTwoB1) -- ++(-0.18,0.65);
    \draw[external] (kTwoB2) -- ++(0.18,0.65);
    \node at (1.7,0.35) {$\mathbb{D}^{(1)}\mathbb{D}^{(1)}$};

    \node[font=\small] at (-5.2,-1.20) {$K^{(3)}$};

    \draw[proper] (-3.8,-1.20) ellipse [x radius=0.75, y radius=0.50];
    \node[multivertex] (kThreeA) at (-3.8,-0.70) {};
    \draw[external] (kThreeA) -- ++(-0.45,0.55);
    \draw[external] (kThreeA) -- ++(0,0.70);
    \draw[external] (kThreeA) -- ++(0.45,0.55);
    \node at (-3.8,-1.95) {$\mathbb{D}^{(3)}$};

    \draw[proper] (0,-1.20) ellipse [x radius=0.75, y radius=0.50];
    \node[multivertex] (kThreeB1) at (-0.43,-0.79) {};
    \node[vertex] (kThreeB2) at (0.48,-0.82) {};
    \draw[external] (kThreeB1) -- ++(-0.42,0.55);
    \draw[external] (kThreeB1) -- ++(0.05,0.68);
    \draw[external] (kThreeB2) -- ++(0.35,0.58);
    \node at (0,-1.95) {$\mathbb{D}^{(2)}\mathbb{D}^{(1)}$};

    \draw[proper] (3.8,-1.20) ellipse [x radius=0.75, y radius=0.50];
    \node[vertex] (kThreeC1) at (3.32,-0.82) {};
    \node[vertex] (kThreeC2) at (3.8,-0.70) {};
    \node[vertex] (kThreeC3) at (4.28,-0.82) {};
    \draw[external] (kThreeC1) -- ++(-0.28,0.60);
    \draw[external] (kThreeC2) -- ++(0,0.70);
    \draw[external] (kThreeC3) -- ++(0.28,0.60);
    \node at (3.8,-1.95)
        {$\mathbb{D}^{(1)}\mathbb{D}^{(1)}\mathbb{D}^{(1)}$};
\end{tikzpicture}
\caption{One-loop diagrams arising in the Dyson
expansion. Each closed line represents the trace of free heat kernels
$K^{(0)}$, and the external legs are insertions of the background field
$A_i^a$. The upper row gives the two-point sector and the lower row the
three-point sector.}
\label{fig:dyson-bookkeeping}
\endgroup
\end{figure}

The $\mathbb{D}^{(1,1)}$ part of the field determinant is organized as
\begin{equation}
    \Delta\Gamma^{(1,1)}
    =
    -\frac12\int_0^\infty\frac{ds}{s}\int\frac{d\omega}{2\pi}
    \int_0^s ds'\int_0^{s'}ds''\,
    {\rm Tr}_4\!\left[
    \mathbb{D}^{(1)}e^{-t\mathbb{D}^{(0)}}
    \mathbb{D}^{(1)}e^{-(s-t)\mathbb{D}^{(0)}} \right]\, ,
\end{equation}
with $t=s'-s''$. Using the formula 
\begin{equation} \label{eq:commutatorformula}
    e^{-t\mathbb{d}_{\parallel,\perp}}\mathbb{D}^{(1)}
    e^{t\mathbb{d}_{\parallel,\perp}}
    =
    \mathbb{D}^{(1)}
    -t[\mathbb{d}_{\parallel,\perp},\mathbb{D}^{(1)}]
    +\frac{t^2}{2}[\mathbb{d}_{\parallel,\perp},
    [\mathbb{d}_{\parallel,\perp},\mathbb{D}^{(1)}]]
    +\dots\, ,
\end{equation}
and carefully computing the commutators with the projectors, one derives the contribution to the unique two-derivative invariant built out of $\mathcal A^a$,
\begin{equation}
    \partial_i\mathcal A^a\,\partial_i\mathcal A^a
    = F_{0i}^aF_{0i}^a
    \qquad (A_i^a=0)\, .
\end{equation}
The gauge-parameter dependence cancels between the fields and ghosts, and Appendix \ref{app:dyson} gives the result
\begin{equation}
\label{eq:Gammakin}
    \Delta\Gamma\big|_{\text{div}, A_i = 0} = C_g \ln L^2\int d\tau\,d^4x\,F_{0i}^aF_{0i}^a\, .
\end{equation}
The logarithmic divergence can be expressed in terms of the momentum renormalization scale $k_*$ as
\be \label{eq:logdiv}
\ln L^2 \simeq \ln \left( \frac{\Lambda_{\rm UV}^2}{k_*^2} \right),
\ee
where $\Lambda_{\rm UV}$ is the ultraviolet cutoff.
The counterterm $C_{g}$ is given by
\begin{equation}\label{Cg}
    C_{g} = -\frac{3 c_2}{8  \sqrt{\lambda}} \, ,
\end{equation}
where
\begin{equation} \label{eq:casimir}
    c_2 = C_2(G)/(4\pi)^2 \, , \quad f^{abc}f^{abd} = C_2(G) \delta^{cd} \, ,
\end{equation}
where $C_2(G)$ is the quadratic Casimir in the adjoint representation of the group $G$. 
\paragraph{Potential term.}
The treatment of the potential part with the background \eqref{eq:bgpot-main} is slightly different. One can still integrate in the auxiliary field $\pi^a$ as in \eqref{eq:piintegrating}, now on the background \eqref{eq:bgpot-main}. After the Gaussian integrations one still observes the decoupling of the sectors, as in \eqref{eq:Trln} with all the contribution from $(b^a, \pi^a,)$ and $(c^a, \bar{c}^a)$ proportional to the second term in \eqref{eq:Trln}. We show below in Sec.~\ref{sec:Sylvester} that this trace has no logarithmic divergence and consequently does not enter into the effective action. This fact has been explicitly verified with the Dyson method. This implies that the whole quantum correction to the action on the background \eqref{eq:bgpot-main} is given by the vector trace with the operator $\mathbb{E}^{ab}_{ij}$ in \eqref{eq:Trln}. The detailed computation of this trace can be found in Appendix~\ref{app:dyson-potential}, here we review it briefly. The heat-kernel expansion \eqref{eq:Kexpansion} above can in fact be read exactly like a proper-time Feynman expansion: the free heat kernel $K^{(0)}=e^{-s\mathbb{D}^{(0)}}$ plays the role of the propagator along the proper-time line, while each insertion of $\mathbb{D}^{(n)}$ is an $n$-point background vertex. To reconstruct the two spatial invariants in \eqref{ctnu}, one keeps the two-point sector with four spatial derivatives on $A_i^a$ and further considers the three-point sector with three spatial derivatives. Schematically,
\begin{equation}
    {\rm Tr} \, K = {\rm Tr} \, K^{(2)} + {\rm Tr} \, K^{(3)}+\dots\, .
\end{equation}
The corresponding contributions can be represented by diagrams shown in
Fig.~\ref{fig:dyson-bookkeeping}. Here $K^{(2)}$ is of the form displayed above in Eq.~\eqref{eq:K2}. The cubic part is the sum of the three proper-time diagrams with vertices
\begin{equation}
    \mathbb{D}^{(3)}\, ,\qquad
    \mathbb{D}^{(2)}\mathbb{D}^{(1)}\, ,\qquad
    \mathbb{D}^{(1)}\mathbb{D}^{(1)}\mathbb{D}^{(1)}\, .
\end{equation}
We apply the perturbative expansion directly to the vector part with $\mathbb{E}_{ij}^{ab}$. Therefore $\mathbb{D}^{(0)}$ is the free operator and $\mathbb{D}^{(i)}$ are the interacting parts in the expansion of
\begin{equation} \label{eq:DwithE}
    \mathbb{D}(i\omega, \partial_i, A) = \omega^2 + \mathbb{E} \, .
\end{equation}
The result of this non-covariant expansion is first obtained as a sum of all allowed contractions of $A_i^a$ and its derivatives. The final step is to combine them into the gauge-invariant operators constructed of the spatial field strength; see Appendix~\ref{app:dyson-potential}. The result is
\begin{equation}
\begin{aligned}\label{ctnu}
\Delta \Gamma\big|_{\text{div}, \mathcal{A}=0} = \ln L^2\int d\tau\,d^4x\,\bigl(C_{\lambda} D_i F_{ik}^a D_j F_{jk}^a 
+ C_{\kappa} f^{abc} F_{ij}^a F_{jk}^b F_{ki}^c \bigr) \, ,
\end{aligned}
\end{equation}
with the counterterm coefficients
\be\label{Ckaplam}
C_\lambda=-\frac{c_2\lambda(35\lambda^2+6\lambda\kappa
+\kappa^2)}{24 \lambda^{3/2}} \, , \quad
C_\kappa =-\frac{c_2\kappa(32\lambda^2+2\lambda\kappa-\kappa^2)}{32 \lambda^{5/2}} \, , 
\ee
where the constant $c_2$ and the log divergence $\ln{L^2}$ were introduced respectively in \eqref{eq:casimir} and \eqref{eq:logdiv}.

\subsection{Sylvester Method}
\label{sec:Sylvester}

We cross-check the expression for the potential term in the effective action by 
employing another method of computing functional traces which is fully covariant at each step of the calculation.
In this section we provide a concise outline of the method, the detailed description of handling functional traces of the form \eqref{eq:Trln} can be found in \cite{Barvinsky:2021ubv}.
For a static background, the divergent part of the functional traces in \eqref{eq:Trln} can be transformed by the following chain of relations: 
\be
\label{Ssqrt}
\begin{aligned}
\frac{1}{2}{\rm Tr} \ln (-\delta^{ab}\delta_{ij}\partial_\tau^2+\mathbb{E}^{ab}_{ij}) 
&=-\frac{1}{2}\int_0^\infty\frac{ds}{s}\,{\rm Tr}\,
{\rm e}^{-s(-\delta^{ab}\delta_{ij}\p_\tau^2+ 
\mathbb{E}^{ab}_{ij})}\\
&=-\frac{1}{2}\int d\tau\, d^4x\,\int
\frac{ds}{s}\,{\rm tr}\,{\rm e}^{-s(-\delta^{ab}\delta_{ij}\p_\tau^2+
\mathbb{E}^{ab}_{ij})}
\delta(\tau-\tau')\,\delta({\bf x}-{\bf
  x}')\,\Big|_{\substack{\tau=\tau'\\{\bf x}={\bf x}'}}\,\\
&=-\frac{1}{2}\int d\tau\, d^4x\int \frac{ds}{s}\,{\rm tr} 
\,{\rm e}^{-s(-\delta^{ab}\delta_{ij}\p_\tau^2+
\mathbb{E}^{ab}_{ij})}\int\frac{d\omega}{2\pi}{\rm e}^{i\omega(\tau-\tau')}
\delta({\bf x}-{\bf x}')\,\Big|_{\substack{\tau=\tau'\\{\bf x}={\bf x}'}}\\
&=-\frac{1}{2}\int d\tau\, d^4x\int \frac{ds}{s}\,\int\frac{d\omega}{2\pi}
\,{\rm e}^{-s\omega^2}{\rm tr}\,{\rm e}^{-s\mathbb{E}^{ab}_{ij}}
\delta({\bf x}-{\bf x}')\,\Big|_{\,{\bf x}={\bf x}'}\\
&=-\frac{1}{4\sqrt{\pi}}\int d\tau\,d^4x\int \frac{ds}{s^{3/2}}\,
{\rm tr}\,{\rm e}^{-s\mathbb{E}^{ab}_{ij}}
\delta({\bf x}-{\bf x}')\,\Big|_{\,{\bf x}={\bf x}'}\\
&=-\frac{\Gamma(-1/2)}{4\sqrt{\pi}}\int d\tau\,d^4x\,
{\rm tr}\,\sqrt{\mathbb{E}^{ab}_{ij}}\,
\delta({\bf x}-{\bf x}')\,\Big|_{\,{\bf x}={\bf x}'}\\
&=\frac{1}{2}\int d\tau\;  {\rm Tr}_4\sqrt{\mathbb{E}^{ab}_{ij}}\;.
\end{aligned}
\ee
One can treat in the same way the second term in (\ref{eq:Trln}) as well. In other words, the traces in \eqref{eq:Trln} can be expressed through purely spatial traces of the square root of the spatial part of the operator:
\be\label{Gsqrt}
\Delta \Gamma [A^a_i(\mathbf{x})] = \frac12  \int d\tau\, {\rm Tr}_4 \sqrt{\mathbb{E}^{ab}_{ij}} - \frac12 \int d\tau\, {\rm Tr}_4 \left(\sqrt{\xi}\delta^{ab} D^2\right) \, .
\ee

First, consider the second term and note that it does not contribute because the divergent part of the functional trace of a local operator vanishes in dimensional regularization, i.e.
\be \label{eq:dimregzero}
{\rm Tr}_4 \left(\delta^{ab} D^2\right)\Big|^{\rm div}=0 \, .
\ee
It happens because in the momentum space functional traces of a local operator are proportional to
\be
\int \frac{d^4 p}{(2\pi)^4} (p^2)^n, 
\ee
with $n$ being a non-negative integer.
Such integrals correspond to power divergencies which are zero in the dimensional regularization. At the technical level this can be seen below from the equation \eqref{UFT}, which contains overall factor $[\Gamma(-n)]^{-1}$. 

The operator $\mathbb{E}$ defined in \eqref{eq:Eoperator} can be represented as 
\be
\mathbb{E} =  \sum_{a=0}^4 
{\cal R}{(a)}
\sum_{4\geq 2k\geq a} \alpha_{a,k} 
D_{i_1} \dots D_{i_{2k-a}} (-D^2)^{2-k},
\ee
where we have suppressed the color indices. The coefficients $\alpha_{a,k}$ are dimensionless functions of the coupling constants $\kappa, \lambda$ and ${\cal R}{(a)}$ are background field tensors constructed from the gauge field strength and its derivatives, characterized by the following dimensionality in inverse length units
\be
{\cal R}{(a)} = O\left(\frac1{l^a}\right).
\ee
The square root of the operator $\mathbb{E}$ admits a similar expansion, but now involving inverse powers of the Laplacian:
\be\label{sqrtEop}
\sqrt{\mathbb{E}} = \sum_{a=0}^\infty  
{\cal R}{(a)}
\sum_{k\geq a/2}^{a+ \delta_{a,0} } \tilde{\alpha}_{a,k} 
D_{i_1} \dots D_{i_{2k-a}} {(-D^2)^{1-k}},
\ee
where $\tilde{\alpha}_{a,k}$ are other dimensionless functions of
the  coupling constants. 
 The number of derivatives, $2k-a$, is bounded from above at each dimensionality $a$. 
First, we note that the operator $\sqrt{\mathbb{E}}$ has 2 free indices and 
all the indices of the derivatives that are not contracted with each other, except for the free indices, must be
contracted with the indices of ${\cal R}(a)$. The latter is bounded by $a$. 
Next, we note that for $a\geq2$ every ${\cal R}(a)$ contains at least one field strength tensor, which is antisymmetric in its indices. Therefore 
when indices of two covariant derivatives contracted with two indices of the same field strength tensor, commutation of the covariant derivatives 
lowers the number of derivatives by 2.
Finally, we have $2k-a\leq a+2\delta_{a,0}$.
Contribution to the logarithmically divergent part of the 1-loop effective action comes only from terms  with background dimensionalities up to $a=6$. 
Since there are finite number of terms for each~$a$, we need to find only the finite number of terms with $a\leq 6$ in the pseudo-differential operator~\eqref{sqrtEop}.

\subsubsection{Square root of the principal symbol}
\label{sec:sylvester-principal-symbol}

To compute the square root of the operator $\mathbb{E}$, we first find the square root of its principal symbol.
The latter 
is obtained by substituting covariant derivatives with momenta, $D_i\mapsto ip_i$, while 
discarding all terms involving the gauge field stress tensors:
\begin{equation}
\mathbb{E}_{ij}({\bf p}) = p^4\Big(\lambda\delta_{ij} +
(\xi-\lambda) \frac{p_i p_j}{p^2} \Big).
\end{equation}
Next, we express this symbol in terms of the transverse and longitudinal projectors:
\begin{equation}
\mathbb{E}_{ij}({\bf p}) =
p^4 \lambda\, {\mathbb{P}^{(T)}}_{ij} + p^4 \xi\,
{\mathbb{P}^{(L)}}_{ij} \,,
\end{equation}
with
\begin{equation}\label{vecproj}
{\mathbb{P}^{(T)}}_{ij} = \delta_{ij} - \frac{p_i p_j}{p^2}, \qquad
{\mathbb{P}^{(L)}}_{ij} = \frac{p_i p_j}{p^2}\,.
\end{equation}
Taking the square root of the principal symbol boils down to taking the square roots of the coefficients in front of the projectors:
\begin{equation}
\label{eq:prinicpal}
\mathbb{Q}({\bf p})_{ij}= p^2\sqrt{\lambda} \, {\mathbb{P}^{(T)}}_{ij} + p^2\sqrt{\xi}\, {\mathbb{P}^{(L)}}_{ij}  \equiv  p^2 \sum_\al u_\al {\mathbb{P}^{(\al)}}_{ij},
\end{equation}
where $\al = T,L$. 

Applying the inverse Fourier transform, we obtain an differential operator on gauge-field fluctuations. As it stands, this operator is not covariant. This, however, is easily remedied by promoting all derivative to the covariant ones. In this way we arrive at an operator
\be\label{Q0}
\mathbb{Q}^{(0)}(D)_{ij} = \sqrt{\lambda} \,\delta_{ij}(-D^2) + (\sqrt{\lambda}-\sqrt{\xi})D_iD_j.
\ee
By construction, the square of this operator coincides with $\mathbb{E}$ in the zeroth order in background field strength.

\subsubsection{Field strength corrections}

We construct an operator $\mathbb{Q}$ whose square reproduces operator $\mathbb{E}$  
perturbatively in powers of the background field strength and its derivatives
\be
\label{Qdecomp}
\mathbb{Q} =  \mathbb{Q}^{(0)}+\mathbb{X}
=\mathbb{Q}^{(0)}+\mathbb{Q}^{(2)}
+\mathbb{Q}^{(3)}+\mathbb{Q}^{(4)}+\mathbb{Q}^{(5)}+\mathbb{Q}^{(6)}
+\ldots ,
\ee
where $\mathbb{X}$ are corrections of positive powers of field strength and its derivatives; the index in parentheses indicates the scaling dimension $a$ of the background field tensors ${\cal R}(a)$ in the expansion (\ref{sqrtEop}). Note that there are no covariant background operators of dimension $1$, which implies absence of a $\mathbb{Q}^{(1)}$ term in (\ref{Qdecomp}). 
Substituting this expansion into the defining relation
\be
\label{basic}
\mathbb{Q}^2={\mathbb{E}}
\ee
yields an equation of the Sylvester type \cite{Sylvester1884},
\be
\mathbb{Q}^{(0)}\mathbb{X}+\mathbb{X}\mathbb{Q}^{(0)}
= \mathbb{Y},
\label{Xeq}
\ee
where $ \mathbb{Y}\equiv\mathbb{E}-\big(\mathbb{Q}^{(0)}\big)^2-
\mathbb{X}^2$.  This nonlinear equation can be solved by iterations because its right hand side is at least linear in  field strength
since the expression $\mathbb{E}-\big(\mathbb{Q}^{(0)}\big)^2 $ does not  have terms with $a=0$  by the construction.
The equation \eqref{Xeq} is solved iteratively.

\subsubsection{Solution of the Sylvester equation}
\label{sec:sylvester-equation}

We start the iteration procedure by setting $\mathbb{X}=\mathbb{Q}^{(2)}$, i.e. equal to the field strength correction of the lowest background dimensionality.
Taking only terms with $a=2$ on both sides of the equation and going from the operators to their $c$-number symbol one obtains a matrix equation 
 \be
\label{Syl}
\mathbb{Q}^{(0)}({\bf p})\mathbb{Q}^{(2)}({\bf p})
+\mathbb{Q}^{(2)}({\bf p})\mathbb{Q}^{(0)}({\bf p})=\mathbb{Y}^{(2)}_2({\bf p})\,,
\ee
where notation $\mathbb{Y}^{(a)}_a$ means part of $\mathbb{Y}^{(a)}$ of order exactly $a$, while
 $\mathbb{Q}^{(0)}({\bf p})$ and $\mathbb{Y}^{(2)}_2({\bf p})$ are the c-number symbols  of operators $\mathbb{Q}^{(0)}$ and $\mathbb{Y}^{(2)}_2$ respectively. 
All matrices depend on the 4-dimensional wavenumber ${\bf p}$. Eq.(\ref{Syl}) is a special case of the Sylvester matrix equation that can be solved by a variety of methods (see e.g. \cite{Sylvester}). Practically, it is convenient to exploit the decomposition in the projectors \eqref{vecproj} to obtain 
\be
\label{Sylsol}
\mathbb{Q}^{(2)}({\bf p})={\rm Syl}[\mathbb{Y}^{(2)}_2({\bf p})]=\frac1{p^2}\sum_{\al,\beta}\frac{1}{u_\al+u_\beta}
\mathbb{P}^{(\al)}\mathbb{Y}_{2}^{(2)}({\bf p})\mathbb{P}^{(\beta)}\,,
\ee
with the sum running over $\alpha,\beta=T,L$.

Going back from momenta to covariant derivatives, one obtains square root of the operator \eqref{sqrtEop} up to $a=2$ terms.


\subsubsection{Higher corrections}

At each order Sylvester equation \eqref{Xeq} yields
\be
\label{Qaeq}
\mathbb{Q}^{(0)}\mathbb{Q}^{(a)}+\mathbb{Q}^{(a)}\mathbb{Q}^{(0)}=
\mathbb{Y}^{(a)}\,,
\ee
with the right-hand sides
\bseq
\label{Ys}
\begin{align}
\label{Y2}
&\mathbb{Y}^{(2)}={\mathbb{E}}-(\mathbb{Q}^{(0)})^2\,,\\
\label{Y3}
&\mathbb{Y}^{(3)}=\mathbb{Y}^{(2)}-\mathbb{Q}^{(0)}\mathbb{Q}^{(2)}
-\mathbb{Q}^{(2)}\mathbb{Q}^{(0)}\,,\\
\label{Y4}
&\mathbb{Y}^{(4)}=\mathbb{Y}^{(3)}-\mathbb{Q}^{(0)}\mathbb{Q}^{(3)}
-\mathbb{Q}^{(3)}\mathbb{Q}^{(0)}-(\mathbb{Q}^{(2)})^2\, ,\\
\label{Y5}
&\mathbb{Y}^{(5)}=\mathbb{Y}^{(4)}-\mathbb{Q}^{(0)}\mathbb{Q}^{(4)}
-\mathbb{Q}^{(4)}\mathbb{Q}^{(0)}-\mathbb{Q}^{(2)}\mathbb{Q}^{(3)}
-\mathbb{Q}^{(3)}\mathbb{Q}^{(2)}\;,\\
\label{Y6}
&\mathbb{Y}^{(6)}=\mathbb{Y}^{(5)}-\mathbb{Q}^{(0)}\mathbb{Q}^{(5)}
-\mathbb{Q}^{(5)}\mathbb{Q}^{(0)}-\mathbb{Q}^{(2)}\mathbb{Q}^{(4)}
-\mathbb{Q}^{(4)}\mathbb{Q}^{(2)}-(\mathbb{Q}^{(3)})^2\;.
\end{align}
\eseq
Note that the r.h.s. of eqs.~(\ref{Ys}) is constructed in such a way that the terms of the leading order in background dimensionality cancel out. Still, the result is non-zero, because of the non-commuting nature of the background covariant derivatives. Thus, the operator $\mathbb{Y}^{(a)}$ consists of terms with background dimensionality $a$ and higher.

Note that $\mathbb{Q}^{(5)}$ can be discarded, and its contributions may be omitted from all $\mathbb{Y}^{(a)}$. 
The reason is that renormalizability of the theory requires that the counterterms have the same structure as the terms in the bare action, 
whose background dimensionality is 6.
While the operator $\mathbb{Q}^{(5)}$ 
has background dimensionality 5 and to produce a 6th order contribution the coefficient functions of $\mathbb{Q}^{(5)}$  must be multiplied by the  operator with unit background dimensionality which, as noted above, do not exist. 
Therefore no combination involving 
$\mathbb{Q}^{(5)}$ can contribute to the divergent part of the one-loop effective action. 
That's why, one may skip the step of solving the Sylvester equation for $\mathbb{Q}^{(5)}$ and instead construct 
$\mathbb{Q}^{(6)}$ using the following expression for $\mathbb{Y}^{(6)}$
\be
\label{Y6new}
\mathbb{Y}^{(6)}=\mathbb{Y}^{(4)}-\mathbb{Q}^{(0)}\mathbb{Q}^{(4)}
-\mathbb{Q}^{(4)}\mathbb{Q}^{(0)}
-\mathbb{Q}^{(2)}\mathbb{Q}^{(3)}
-\mathbb{Q}^{(3)}\mathbb{Q}^{(2)}
-\mathbb{Q}^{(2)}\mathbb{Q}^{(4)}
-\mathbb{Q}^{(4)}\mathbb{Q}^{(2)}-(\mathbb{Q}^{(3)})^2\;.
\ee
Iterative solution of the Sylvester equations yields the square root of $\mathbb{E}$ in the form the series (\ref{sqrtEop}); see Appendix~\ref{app:sylvester} for 
more details.

\subsubsection{Universal functional traces}

To compute the effective action, we take the trace 
of the series (\ref{sqrtEop}). It involves the objects of the form
\be
D_{i_1}\dots D_{i_p} \frac1{(-D^2)^N}\hat{\delta}(x,y)\Big|_{x=y}\;,
\ee
where $\hat \delta(x,y)$ denotes the coordinate $\delta$-function multiplied by unit matrix in color and vector spatial indices. 
These are the so-called universal functional trace (UFT) \cite{Barvinsky:1985an}.
To evaluate a UFT we rewrite it with the help of integral representation of the gamma function and use small time asymptotic Schwinger--DeWitt
expansion for the heat kernel of the minimal second order operator~\cite{PhysRep,Scholarpedia}. In four-dimensional flat spacetime it reads, 
\be\label{UFT}
\begin{split}
&D_{i_1}\dots D_{i_p} \frac1{(-D^2)^N}\hat{\delta}(x,y)\Big|_{x=y}= \frac1{\Gamma(N)} D_{i_1}\dots D_{i_p} \int_0^\infty ds\,s^{N-1} e^{-s D^2}\hat{\delta}(x,y)\Big|_{x=y}\\
&= \frac1{\Gamma(N)} \frac1{16\pi^2}\int_0^\infty ds\,s^{N-3}
D_{i_1}\dots D_{i_p}\left(e^{-\frac{(x-y)^2}{4s}} \sum_{n=0}^\infty s^n \hat{a}_n(x,y) \right)\Big|_{x=y},
\end{split}
\ee
where $\hat{a}_n(x,y)$ are HAMIDEW or Gilkey--Seely coeﬃcients. 
These coefficients are computed in Appendix~\ref{app:sylvester}.

\vspace{0.5cm}

After extraction of the square root of the operator $\mathbb{E}$ and evaluation of all required UFTs, the divergent part of the effective action 
\eqref{Gsqrt} can be evaluated.
The calculation by Sylvester method agrees with one by Dyson method by giving the same results \eqref{ctnu}--\eqref{Ckaplam}.

 \section{$\beta$-functions and RG flows}
\label{sec:beta-functions}
We can now translate the divergent effective action \eqref{eq:Gammakin}, \eqref{ctnu} into the full set of $\beta$-functions and infer the properties of the RG flow. 

\subsection{$\beta$-functions}
We define the $\beta$-functions as logarithmic derivatives of renormalized couplings with respect to the RG reference momentum scale $k_*$ (see eq.~(\ref{eq:logdiv})),
\be
\beta_\upsilon \equiv \frac{d \upsilon _R}{d \ln k_*} \, , \quad  \upsilon=g, \lambda, \kappa \, .
\ee
Note that due to the anisotropic scaling of space and time, the logarithms of the momentum and the energy are related via
\begin{equation}
    \ln k_* = \frac{1}{z} \ln E_* = \frac{1}{2} \ln E_* \, .
\end{equation}
Comparing the action \eqref{lag} with the divergent part of the one-loop effective action \eqref{ctnu} one can read off the renormalized couplings
\be
\begin{aligned}
 \left(\frac1{2g^2} \right)_{\rm R} &= \frac1{2g^2} + C_g  \ln \left(\frac{\Lambda_{UV}}{k_*}\right)^2 ,\\
\left(\frac{\lambda}{2g^2} \right)_{\rm R} &= \frac{\lambda}{2g^2} + C_{\lambda} \ln \left(\frac{\Lambda_{UV}}{k_*}\right)^2, \\
\left(\frac{\kappa}{3g^2} \right)_{\rm R}   &= \frac{\kappa}{3g^2} + C_{\kappa}  \ln \left(\frac{\Lambda_{UV}}{k_*}\right)^2 \, .
\end{aligned}
\ee
For convenience, we reproduce here the formulae for the counterterms,
\begin{equation} \label{eq:counterterms}
C_{g} = -\frac{3 c_2}{8  \sqrt{\lambda}} \, , \quad C_\lambda=-\frac{c_2\lambda(35\lambda^2+6\lambda\kappa
+\kappa^2)}{24 \lambda^{3/2}} \, , \quad C_\kappa =-\frac{c_2\kappa(32\lambda^2+2\lambda\kappa-\kappa^2)}{32 \lambda^{5/2}} \, ,
\end{equation}
with $c_2$ defined in \eqref{eq:casimir}.
Therefore the $\beta$-functions have the form
\be
\beta_g = 2 g^3 C_g \, , \quad
\beta_{\lambda} = -4 g^2 C_{\lambda} + 4 g^2 \lambda C_g \, , \quad
\beta_{\kappa} = -6 g^2 C_{\kappa} + 4 g^2 \kappa C_g \, .
\ee
Substituting the coefficients  $C_{g,\kappa,\lambda}$ gives, 
\begin{align}
    \beta_{g} &= -\frac{3}{4} c_2 \frac{g^3}{\sqrt{\lambda}} \, ,\\
    \beta_{\lambda} &= \frac{13}{3}c_2 g^2 \sqrt{\lambda}
        \left(1 + \frac{3}{13} \frac{\kappa}{\lambda}
        + \frac{1}{26} \frac{\kappa^2}{\lambda^2} \right) \, ,\\
    \beta_{\kappa} &= \frac{9}{2} c_2 g^2 \frac{\kappa}{\sqrt{\lambda}}
        \left(1 + \frac{1}{12} \frac{\kappa}{\lambda}
        - \frac{1}{24} \frac{\kappa^2}{\lambda^2} \right) \, .
\end{align}

It is convenient convenient to introduce the following 
parameterization of the couplings,\footnote{At \(\varrho=0\), these variables are related to the variables used in Ref.~\cite{Horava:2008jf} as follows: \(\eta=g_{\rm H}/e_{\rm H}\) and
\(\mathcal{G}=e_{\rm H}g_{\rm H}\).}
\begin{equation}
    \mathcal{G}=\frac{g^2}{2\sqrt{\lambda}} \, ,\qquad \eta=\frac1{\sqrt{\lambda}} \, ,
    \qquad
    \varrho=\frac{\kappa}{\lambda} 
     \, .
    \label{eq:chi-variables}
\end{equation}
In these variables the action \eqref{lag} is
\begin{equation}
\label{eq:chi-action}
S = \frac1{2\mathcal{G}}\int d\tau\,d^4x \left[
    \frac{\eta}{2} F^a_{i0}F^a_{i0}
    + \frac{1}{2\eta} D_i F^a_{ik}\, D_j F^a_{jk}
    + \frac{\varrho}{3\eta}\,
    f^{abc} F^a_{ij}F^b_{jk}F^c_{ki}\right] \;,
\end{equation}
whereas the $\beta$-functions read
\begin{align}
\label{betaG}
    \beta_{\mathcal{G}}
    &=-\frac{c_2}{6}\,\mathcal{G}^2
      \left(44+6\varrho+\varrho^2\right) \, , \\
      \beta_{\eta}
      \label{betaeta}
    &=-\frac{c_2\mathcal{G}}{6}\,
      \eta\left(26+6\varrho+\varrho^2\right) \, , \\
\label{betarho}
    \beta_{\varrho}
    &=\frac{c_2\mathcal{G}}{24}\,
      \varrho
      \left(8-30\varrho-17\varrho^2\right) \, .
\end{align}
Note that at fixed renormalization scale, the coupling \(\eta\) can be absorbed by a rescaling of the time variable and temporal component of the gauge field,
\begin{equation}
    \tau = \eta \tau' \, , \quad \mathcal{A} = \eta^{-1} \mathcal{A}' \, ,
\end{equation}
with the spatial coordinates unchanged. However, the deviation of $\eta$ from unity will be 
regenerated by the RG flow, since $\eta$ depends on the renormalization scale. Note also
that with several gauge fields only one such time normalization can be fixed, and ratios of $\eta$'s cannot be scaled away.

We see from \eqref{betarho} that the detailed-balance condition $\varrho=0$ is preserved by the RG flow, consistently with the general framework of stochastic quantization \cite{Zinn-Justin:1986nph}.  On the ray \(\varrho=0\), the coupling $\mathcal{G}$ is identified with the squared coupling of the four-dimensional Yang--Mills theory,  \(g_{\rm YM}^2\) \cite{Horava:2008jf}. 
Equation \eqref{betaG} then gives \(\beta_{\mathcal{G}}=-(22/3)c_2\mathcal{G}^2\), which is precisely the
standard one-loop $\beta$-function for \(g_{\rm YM}^2\).
On the same ray the second equation gives \(\beta_{\eta}=-(13/3)c_2\mathcal{G}\eta\). This is the one-loop renormalization of the relative normalization of time and space. Both results coincide with the detailed-balance flow discussed in \cite{Horava:2008jf}. In the language of stochastic quantization, the first statement is the one-loop equality of the stochastic and standard $\beta$-functions \cite{MunozSudupe:1985opf,MunozSudupe:1986ai,Okano:1986vr,Okano:1989kj,Bern:1986jj}. The second is the renormalization of the stochastic time. The same coefficient $13/3$ governs the renormalization of the Monte-Carlo time step in the Langevin lattice algorithm for QCD \cite{Ukawa:1985hr,Batrouni:1985jn,Fukugita:1986tg}, as discussed from the five-dimensional point of view in~\cite{Baulieu:1999wz}.

To make the flow structure manifest, we use a modified RG parameter,
\begin{equation} \label{eq:RG time}
    d \mu = 2c_2\mathcal{G}\, d \ln k_{*} \, .
\end{equation}
For $\mathcal{G}>0$ the RG parameter $\mu$ increases with $k_*$, so the orientation of the flow is preserved. 
The $\beta$-functions in terms of the new couplings $\chi$,
\begin{equation}
    \quad
    \frac{d \chi}{d \mu} = \tilde{\beta}_{\chi} \, , \quad  \chi = \mathcal{G}, \eta, \rho \, ,
\end{equation}
are given by
\begin{subequations} \label{eq:betas}
\begin{equation} \label{eq:betaG}
\tilde{\beta}_{\mathcal{G}} =
    - \frac{1}{12}  \mathcal{G}
    \left(44 + 6 \varrho + \varrho^2 \right) \, ,
\end{equation}
\begin{equation}\label{eq:betaeta}
\tilde{\beta}_{\eta} =
    -\frac{1}{12}\eta\left(26 + 6 \varrho+ \varrho^2 \right) \, ,
\end{equation}
\begin{equation}\label{eq:betarho}
\tilde{\beta}_\varrho =  \frac{1}{48}  \varrho \left(8 - 30 \varrho - 17 \varrho^2 \right) \, .
\end{equation}
\end{subequations}
We notice that the running of $\varrho$ decouples from the running of $\eta$ and $\mathcal{G}$. The functions $\tilde{\beta}_{\eta, \mathcal{G}}$ share a common feature: up to a negative overall coefficient, they equal the corresponding coupling times a quadratic polynomial in $\varrho$, and both polynomials are strictly positive for real $\varrho$. 
Since $\tilde{\beta}_{\eta, \mathcal{G}}$ are negative, the couplings $\eta$ and ${\cal G}$ vanish asymptotically in the UV. \footnote{We will show shortly that despite $\mathcal{G} \rightarrow 0$, relation \eqref{eq:RG time} still gives $\mu \rightarrow \infty$ for $k_* \rightarrow \infty$.}
From \eqref{eq:chi-action} one can see that the coupling $\mathcal{G}$ is special because it controls the overall strength of the gauge-field interactions.
Vanishing of ${\cal G}$ then implies that the theory is asymptotically free.

There are three fixed values of the coupling $\varrho$, determined by the zeroes of $\tilde{\beta}_\varrho$,
\be
\label{eq:fixedrho}
\varrho_{A} = -2, \quad \varrho_{B} = \frac4{17}, \quad \varrho_{C} = 0.
\ee
Note that for each of these $\varrho$-values, the couplings  
$\eta$ and $\mathcal{G}$ still run. Thus the conditions (\ref{eq:fixedrho}) determine fixed rays of the RG flow, rather than fixed points. We will see below that the ray $\varrho=0$ is IR attractive (UV-repulsive), whereas the situation is opposite for the rays $\varrho=-2$ and $\varrho=4/17$. 

Equations \eqref{eq:betas} admit an analytic solution, which is, however, not very illuminating. We present it in Appendix~\ref{app:beta-solutions}. 

\subsection{RG flows and fixed points}

Let us look more closely at the fixed points. In the vicinity of a fixed point, the RG flow is encoded by the stability matrix $B_i^{\:\:j}$,
\be
\tilde{\beta}_{\chi_i} = \sum_j B_i^{\:\:j} \left( \chi_j - \chi_j^* \right) + O\left((\chi - \chi^*)^2\right), 
\quad B_i^{\:\:j} \equiv \frac{\partial \tilde{\beta}_{\chi_i}}{\partial \chi_j}\Big|_{\chi = \chi^*},
\ee
where $\chi_i^*$ denote the fixed-point values of the couplings. The eigenvalues $\theta^J$ of the stability matrix $B_i^{\:\:j}$ govern the linearized flow in the vicinity of the fixed point. 
For the RG trajectories running from the ultraviolet to the infrared,
eigendirections with $\mathrm{Re}\,\theta^J > 0$ are attractive, while those with $\mathrm{Re}\,\theta^J < 0$ are repulsive.

Explicit form of the stability matrix is
\be
B_i^{\:\:j} = 
\left(
\begin{matrix}
-\frac1{12}(44+6\varrho^* + \varrho^{*2}) & 0 & - \frac{{\cal G}^*}6(3+\varrho^*)\\
0 & -\frac1{12}(26+6\varrho^* + \varrho^{*2})  & -\frac{\eta^*}{6}(3+\varrho^*)\\
0 & 0 & \frac1{48}(8-60\varrho^* -51 \varrho^{*2})
\end{matrix}
\right).
\ee
The matrix is upper triangular, therefore
its eigenvalues are simply the diagonal elements
\be
\begin{aligned}
\theta_{\cal G} (\varrho^*) &= \frac{d\tilde{\beta}_{\cal G}}{d{\cal G}}\Big|_{\varrho=\varrho^*} = -\frac1{12}(44+6\varrho^* + \varrho^{*2}),\\
\theta_{\eta} (\varrho^*) &= \frac{d\tilde{\beta}_{\eta}}{d{\eta}}\Big|_{\varrho=\varrho^*} = -\frac1{12}(26+6\varrho^* + \varrho^{*2}),\\
\theta_{\varrho} (\varrho^*) &= \frac{d\tilde{\beta}_{\varrho}}{d{\eta}}\Big|_{\varrho=\varrho^*} = \frac1{48}(8-60\varrho^* - 51\varrho^{*2}).\\
\end{aligned}
\ee
Note that all eigenvalues are real numbers. Eigenvalues  $\theta_{\cal G} (\varrho^*) $ and $\theta_{\eta} (\varrho^*)$ are strictly negative for any value of $\varrho^*$, while $\theta_{\varrho} (\varrho^*)$ take the following values,
\be
\begin{aligned}
\theta_\varrho (A) &= -\frac{19}{12}\,, \qquad \theta_\varrho (B) = -\frac{19}{102}\,, \qquad \theta_\varrho (C) = \frac16 \, . 
\end{aligned}
\ee
Therefore, along the flow toward IR, the fixed points $A$ and $B$ are repulsive, while the detailed-balance point $C$ is attractive. Conversely, towards UV, $A$ and $B$ are attractive and $C$ is repulsive. As shown explicitly in
Appendix~\ref{app:beta-solutions}, flowing upward in the RG, generic
trajectories with $\varrho<0$ approach $A$ asymptotically, while generic
trajectories with $\varrho>0$ approach $B$ asymptotically.  No 
trajectory reaches $A$, $B$, or $C$ at finite RG time. 

The RG equation for the overall coupling $\mathcal{G}$ can be easily integrated to give
\begin{equation}\label{calGmu}
    \mathcal{G}(\mu) = \mathcal{G}(0) \exp{\Big(- \frac{1}{12} \int_{0}^{\mu} d\mu'\, \left(44 + 6 \varrho(\mu') + \varrho^2(\mu')\right)\Big)}\,.
\end{equation}
For the fixed values of $\varrho$ in \eqref{eq:fixedrho} we have immediately
\begin{equation}
    \mathcal{G}(\mu)=\mathcal{G}(0)e^{-a_\ast\mu} \, , \qquad
    a_A=3 \, , \quad a_B=\frac{1095}{289} \, , \quad a_C=\frac{11}{3} \, .
\end{equation}
Fixing RG parameter at some scale $k_0$, $\mu(k_0)=0$, and integrating its definition on a fixed ray gives
\begin{align*}
    \log\frac{k_*}{k_0}
    &=\int_0^\mu\frac{d\mu'}{2c_2\mathcal{G}(\mu')}
      =\frac{e^{a_*\mu}-1}{2a_*c_2\mathcal{G}(0)} \, , \\
     \implies \mu&=\frac1{a_*}\log\left[1+2a_*c_2\mathcal{G}(0)
      \log\frac{k_*}{k_0}\right] \, .
\end{align*}
Thus although $\mathcal{G}$ vanishes, $\mu$ still grows with $k_*$. The same conclusion holds for generic UV trajectories: $\varrho$ remains bounded, so \eqref{calGmu} keeps $\mathcal{G}$ positive at finite $\mu$, while $\mathcal{G}(\mu)\leq\mathcal{G}(0)$ for $\mu\geq0$ ensures that the integral for $\log(k_*/k_0)$ diverges as $\mu\to\infty$.

\begin{figure}[h]
    \centering
    \begin{subfigure}[t]{0.45\linewidth}
        \centering
        \includegraphics[width=\linewidth]{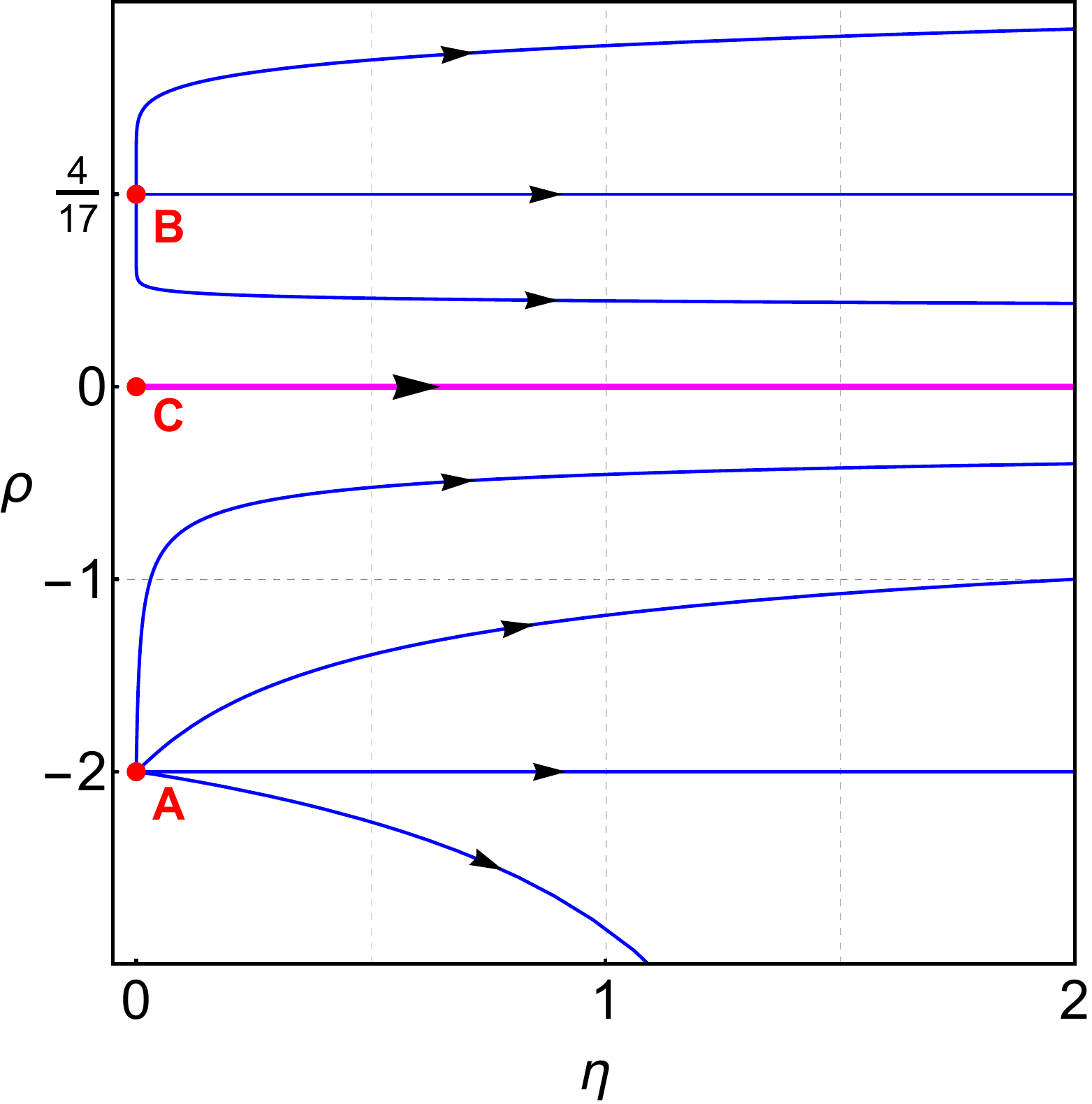}
        \caption{Flow in the \protect$(\eta,\varrho)$ projection.}
        \label{fig:lamrho}
    \end{subfigure}
    \hfill
    \begin{subfigure}[t]{0.45\linewidth}
        \centering
        \includegraphics[width=\linewidth]{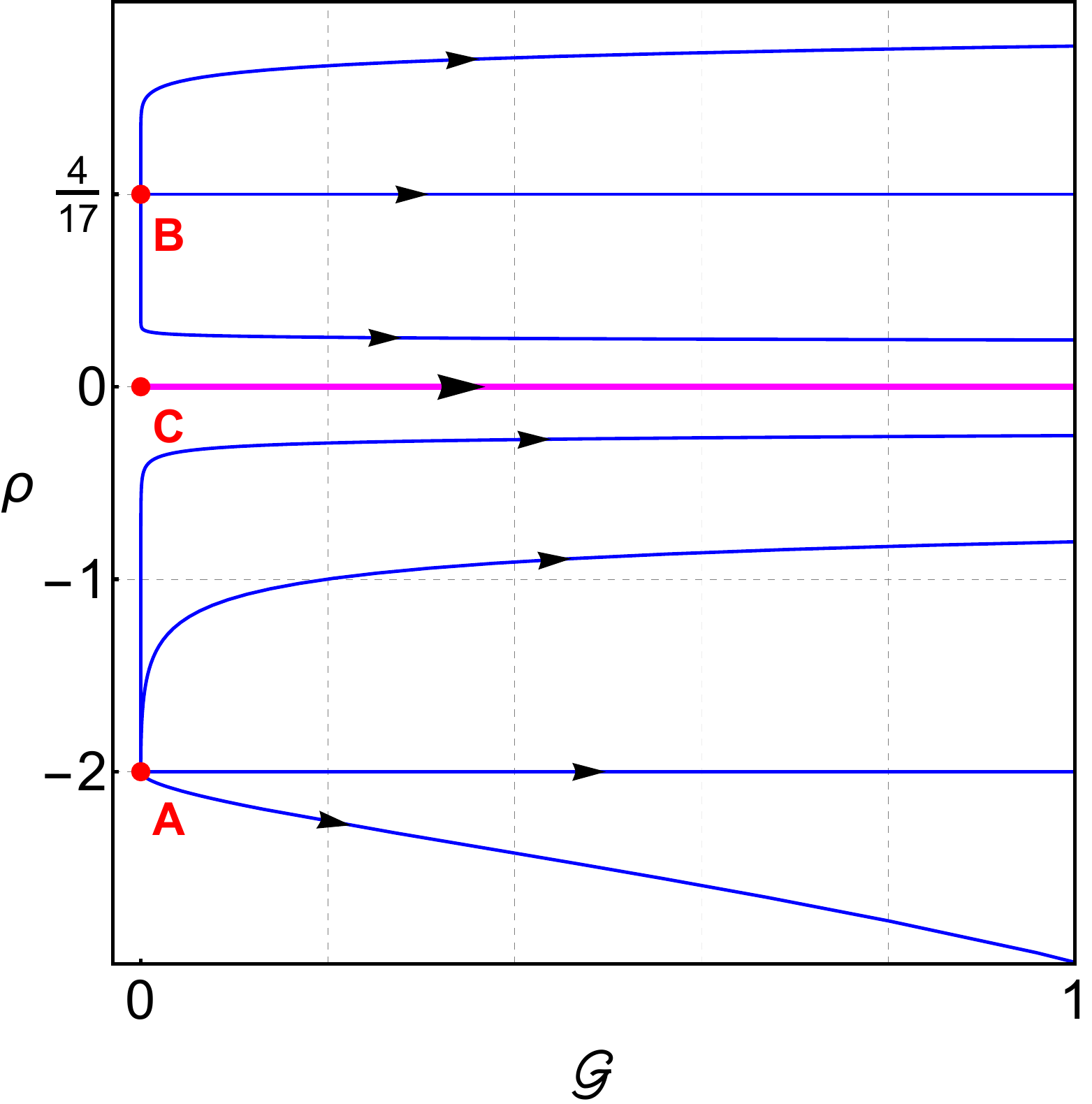}
        \caption{Flow in the  $(\mathcal{G},\varrho)$ projection.}
        \label{fig:Grho}
    \end{subfigure}
    \caption{RG-flow projections on the plane $(\eta,\varrho)$ (left) and $({\cal G},\varrho)$ (right). The arrows show the direction from UV to IR. }
    \label{fig:rgflows}
\end{figure}

The running of $\eta$ is related directly to that of $\mathcal{G}$. Subtracting their logarithmic $\beta$-functions cancels all $\varrho$-dependent terms,
\begin{align*}
    \frac{d}{d\mu}\log\frac{\eta}{\mathcal{G}}
    &=\frac{\tilde{\beta}_{\eta}}{\eta}
      -\frac{\tilde{\beta}_{\mathcal{G}}}{\mathcal{G}}\\
    &=-\frac{26+6\varrho+\varrho^2}{12}
      +\frac{44+6\varrho+\varrho^2}{12}
      =\frac{3}{2} \, .
\end{align*}
Integrating from $0$ to $\mu$ gives the exact one-loop relation along any trajectory,
\begin{equation}
\label{eq:eta-over-calG}
    \frac{\eta(\mu)}{\mathcal{G}(\mu)}
        =
        \frac{\eta(0)}{\mathcal{G}(0)}
        e^{\frac{3}{2} \mu} \, .
\end{equation}
On a fixed ray, this gives $\eta(\mu)=\eta(0)e^{-(a_*-3/2)\mu}$, which also vanishes in UV since all three values of $a_*$ exceed $3/2$.
All in all $\varrho_A$, $\varrho_B$, and $\varrho_C$ are all asymptotically free UV fixed ratios. The first two provide the generic UV completions of the theory. The invariant detailed-balance ray $\varrho_C=0$ is also asymptotically free, but it is not reached by a generic flow up the energy because any nonzero perturbation of $\varrho$ runs instead toward $A$ or $B$ in the UV. Fig.~\ref{fig:rgflows} shows two projections of the RG flow.

\subsection{Infrared Behavior}

We have seen that the detailed-balance ray $\varrho=0$ is IR attractive.
For $\varrho \neq 0$ near detailed balance, dividing the logarithmic one-loop flow equations gives
\begin{align*}
    \frac{d \log |\varrho|}{d \log \mathcal{G}}
    &= \frac{\tilde{\beta}_{\varrho} / \varrho}
             {\tilde{\beta}_{\mathcal{G}} / \mathcal{G}} \\
    &= -\frac{8 - 30 \varrho - 17 \varrho^{2}}
              {4 (44 + 6 \varrho + \varrho^{2})}
       \underset{\varrho \to 0}{\longrightarrow} -\frac{1}{22} \, .
\end{align*}
Integrating the leading term from reference values $(\varrho_0, \mathcal{G}_0)$ on the same trajectory yields
\[
    \log \frac{|\varrho|}{|\varrho_0|}
    \simeq -\frac{1}{22} \log \frac{\mathcal{G}}{\mathcal{G}_0} \, ,
\]
and hence
\be
\label{eq:rhoasG}
    |\varrho| \propto \mathcal{G}^{-1/22} \, . 
\ee
On the interval $\varrho\in(-2,4/17)$ the coupling $\varrho$ slowly approaches the detailed- balance value $\varrho  = 0$. The coupling $\mathcal{G}$
exponentially grows in IR for fixed $\varrho = 0$
\be
\mathcal{G}(\mu)\Big|_{\mu\to-\infty} \propto \mathcal{G}(0) \exp{\left(11|\mu|/3 \right)}\,,
\ee 
hence we enter the strong coupling regime $\mathcal{G} \sim 1$. 

Here we are facing three options:
\begin{enumerate}

\item Exactly on the detailed balance ray the theory is expected to be equivalent to the $4$-dimensional Euclidean Yang--Mills in its equal-time sector and so behaves in the strongly coupled regime in the same way. The expected four-dimensional mass gap implies exponential spatial decay of connected gauge-invariant correlators. Whereas confinement should be reflected in an area law for spatial Wilson loops.

\item If we start in the UV slightly off the detailed balance and so manage to approach the detailed balance condition before entering the strong coupling with rate given by \eqref{eq:rhoasG}, presumably the theory starts to resemble the detailed-balance one, and so, again, we should have 4-dimensional Euclidean Yang-Mills physics. 

\item If we enter the strong coupling regime far away from the detailed balance, the theory can be qualitatively different. 
\end{enumerate}

Finally, if one ``turns on'' the relevant deformation given by the $F^2$ term in \eqref{eq:relevant} the flow, as we found it with only marginal operators, will be ``cut'' and the theory at low energies will be weakly coupled $5$-dimensional Yang-Mills \footnote{Indeed, in 5 dimensions Yang-Mills coupling $g^2_{\rm YM}$ has mass dimension equal to $-1$ and thus enters into the observables multiplied by an appropriate, positive, power of energy. At low energies this implies weak coupling.}

 \section{Conclusions}
\label{sec:conclusions}


We have computed the one-loop renormalization group flow of
five-dimensional Yang--Mills theory with $z=2$ anisotropic scaling, for a
compact simple gauge group and for the most general parity-even marginal
spatial potential.
The beta function of the overall gauge coupling
agrees with the result obtained from the stochastic quantization at the detailed
balance. The main new result is the full one-loop flow of the spatial
potential away from the detailed balance, including the cubic field-strength
coupling and all of its contributions to $\beta_\lambda$ and $\beta_\kappa$.
The agreement of the two independent heat-kernel computations gives a useful
check on these coefficients.

The marginal flow has three asymptotically free ultraviolet fixed points. Two of them are UV-attractive and therefore give generic perturbative UV
completions of the pure-gauge theory. The third point is the detailed-balance point. It is asymptotically free only on the invariant detailed-balance ray,
but it is unstable against generic marginal deformations in the UV. The same ray is attractive when the flow is followed toward the infrared: an open set of UV data is drawn toward the detailed-balance direction. This IR statement
has two independent limitations. First, the overall coupling $\mathcal G$
grows along the flow, so the deep IR is outside perturbation theory. Second, the present truncation keeps only marginal operators, whereas the relevant
operator $F_{ij}^2$ must eventually be included in any complete long-distance
description.

An important part of our analysis was the calculation of the divergent part of the one-loop effective action, which was performed in the background-field formalism around static backgrounds. The main obstacle in such a calculation was the fact that the application of standard heat-kernel techniques to the operators at hand is not straightforward. This is because their spatial part is non-minimal, i.e. the higher-derivative terms are not powers of the spatial Laplacian, and because time and space derivatives are treated differently. The operators are of second order in time derivatives and up to fourth order in spatial derivatives. We employed two independent heat-kernel methods. The first is based on a Dyson expansion of the heat kernel in the background fields, with differential projectors used to keep the dependence on the gauge parameter explicit. The second approach reduces the five-dimensional trace to the trace of a spatial square-root operator, allowing the corresponding Sylvester equations to be solved and the resulting universal functional traces to be evaluated. The agreement between the two independent calculations provides a non-trivial and powerful check of the resulting counterterms. Beyond this consistency check, our analysis establishes a heat-kernel framework applicable to a broader class of anisotropic gauge theories with higher-order spatial derivatives and non-minimal fluctuation operators. We therefore expect these methods to be useful for extending one-loop calculations to other theories with similar anisotropic structures.

Finally, the pure-gauge model also clarifies the status of complex critical exponents
in this class of Lorentz-violating gauge theories. Although such exponents appear at the fixed points of the projectable Ho\v rava gravity
\cite{Barvinsky:2024svc}, they cannot occur in the reduced flow studied here:
after the overall coupling is separated, we find that
the stability matrix is upper-triangular and therefore its eigenvalues are necessarily real.
This should be regarded as a
structural limitation of the minimal pure-gauge theory, not as evidence that complex exponents are absent more generally. A meaningful search for them in Lifshitz gauge theory requires a genuinely multidimensional reduced coupling
space. Coupling the gauge sector to matter, 
especially interacting fermions, is the natural extension in which this question can be revisited.


\section*{Acknowledgments}

We thank Evgeny Ivanov and Nikita Kolganov for invaluable discussions. 
The work of A.B. and A.K. is  supported by the Foundation for Theoretical Physics Development ``Basis''. 
The work of J.R and S.S. is supported by the Natural Sciences and Engineering Research Council (NSERC) of Canada.
Research at Perimeter Institute is supported in part by the Government
of Canada through the Department of Innovation, Science and Economic
Development Canada and by the Province of Ontario through the Ministry
of Colleges and Universities. The work of J.R. is also supported by the Villum Young Investigator
Programme under project No. 71589. The Center of Gravity is a Center of Excellence funded by the Danish National Research Foundation under grant No. 184.

\appendix

 \section{Quadratic action for fluctuations}
\label{app:quadratic-action}

In this appendix we provide details on the derivation of the spatial Hessian $\mathbb{E}^{ab}_{ij}$. By definition such Hessian is a second functional derivative of the action with the respect to spatial fluctuations.

We start with the variations of the gauge field strength tensor and its covariant derivative
\be
\begin{split}
\delta F^a_{ij} &= D_i a_j^a - D_j a_i^a =2 D_{[i}a^a_{j]}\,, \quad \delta^2 F^a_{ij} = 2  f^{abc} a_i^b a_j^c\,,\\
\delta D_i X^a &=  f^{abc} a_i^b X^c \,.
\end{split}
\ee

Kinetic part of the action does not contribute to the spatial part of Hessian. Therefore we need to compute only second variations of the potential terms in the Lagrangian reads \eqref{lag}. Quadratic in quantum fields first potential term reads
\be
\begin{split}
&-\frac{\lambda}2\int dt\,d^4x\, D_i F^a_{ik}\, D_j F^a_{jk} \simeq -\frac{\lambda}2\int dt\,d^4x\, \Big(2 \delta D_i \delta F^a_{ik}\, D_j F^a_{jk} +  (\delta D_i F^a_{ik})^2 \\
&+ 2 \delta D_i  F^a_{ik}\, D_j \delta F^a_{jk} + D_i  \delta^2 F^a_{ik}\, D_j F^a_{jk}+  ( D_i \delta F^a_{ik})^2\Big)\\
&=-\frac{\lambda}2\int dt\,d^4x\, \Big(4 f^{abc} a_i^b D_j F^a_{jk} D_{[i} a^c_{k]} + \left( f^{abc} a_i^b F^c_{ik} \right)^2
+ 4  f^{abc} a_i^b F^c_{ik} D_j D_{[j} a^a_{k]}\\
&- 2  f^{abc}  a_i^b a_k^c D_i D_j F^a_{jk} + a_i^a (D^2)^2 a_i^a   - 2   a^a_i D_j D_i D^2 a^a_j  +   a^a_i D_k D_i D_j D_k a^a_j \Big).
\end{split}
\ee
While quadratic in quantum fields second potential term is
\be
\begin{aligned}
&-\frac{\kappa}3\, \int dt\,d^4x\, f^{abc} F^a_{ij} F^b_{jk} F^c_{ki} 
\simeq -\kappa\, \int dt\,d^4x\,f^{abc}\frac12\left(\delta^2 F_{ij}^a F^b_{jk} 
+2 \delta F^a_{ij} \delta F^b_{jk}\right) F^c_{ki} \\
&=-\kappa\, \int dt\,d^4x\,f^{abc}\left(  f^{ade} a_i^d a_j^e \,  F^b_{jk}F^c_{ki} +  4 D_{[i}a^a_{j]} D_{[j}a^b_{k]} F^c_{ki} \right) , \\
&=-\kappa\, \int dt\,d^4x\,f^{abc}\Big(  f^{ade} a_i^d a_j^e \,  F^b_{jk}F^c_{ki} - 2 a^a_j F^c_{ki} D_i D_j a^b_k - 2 a^a_j D_i F^c_{ki} D_j a^b_k  \\
&+ a^a_j F^c_{ki}D_i  D_k a^b_j+ a^a_j D_i F^c_{ki} D_k a^b_j + a_i^a F^c_{ki} D^2 a_k^b + a^a_i D_j F^c_{ki} D_j a^b_k  \Big)\,.
\end{aligned}
\ee

\section{Dyson method}
\label{app:dyson}
This appendix supplements the Dyson discussion in Sec. \ref{sec:formulation}. The general definition of the one-loop effective action, the trace-log representation, the Schwinger parametrization and the basic proper-time expansion are given there. Here we keep only the background-specific ingredients needed to obtain the logarithmic divergences. Similar method was applied to non-projectable Ho\v rava gravity in \cite{Blas2025}, using a special gauge choice. Here we apply it to Yang--Mills theory in arbitrary $\xi$-gauge by introducing
transverse and longitudinal differential projectors.

We use the two static backgrounds introduced in \eqref{eq:bgkin-main} and \eqref{eq:bgpot-main}. 
On the background \eqref{eq:bgkin-main} the non-local $b$-sector is first localized by the auxiliary field described in Sec. \ref{sec:formulation}. The remaining determinant is then computed from a local operator acting on $(a_i^a,b^a,\pi^a)$. 
On the spatial background \eqref{eq:bgpot-main} the auxiliary field $\pi^a$ is unnecessary, and the calculation reduces directly to the vector determinant in \eqref{eq:Trln}. We use Mathematica \cite{Mathematica} package xAct \cite{xAct} to perform the calculations. 

\subsection{Kinetic term}
\label{app:dyson-kinetic}
The effective action \eqref{eq:kinetic-trlog},
\begin{equation}
    \Delta \Gamma[\mathcal{A}] = \frac{1}{2}\operatorname{Tr}\ln\mathbb D
       - \operatorname{Tr}\ln\mathbb B \equiv \Delta \Gamma \Big|_{\text{fields}} + \Delta \Gamma \Big|_{\text{ghosts}},
\end{equation}
is split into two parts. We first consider the field contribution. After the localization of the $b$-sector described in Sec. \ref{sec:formulation}, the fluctuations $a^a_i$, $b^a$ and $\pi^a$ are coupled through a local $3\times3$ operator. Its determinant gives the field term in \eqref{eq:kinetic-trlog}. We expand the operators in powers of ${\mathcal{A}}^a$, as in (\ref{eq:Dexpansion}), with
\begin{equation}
    \mathbb{D}^{(0)} = \begin{pmatrix}
    \mathbb{d}_{\perp} \delta_{ab} \mathbb{P}_{ij} + \mathbb{d}_{\parallel} \delta_{ab} \mathbb{L}_{ij} & 0 & 0 \\
    0  & -\Delta \delta_{ab} & \omega \delta_{ab} \\
    0  & -\omega \delta_{ab} & - \xi\Delta \delta_{ab}
    \end{pmatrix} \, ,
\end{equation}
with the scalar operators $\mathbb{d}_\perp$ and $\mathbb{d}_\parallel$ given in \eqref{eq:smallds}. Higher-order operator have the form,
\begin{equation}
\label{eq:D1}
\mathbb{D}^{(1)} = f_{abc}\begin{pmatrix}
2 i\omega \mathcal{A}^{c}\, \delta_{ij}\,   &
2 
 \partial_i \mathcal{A}^{c} 
& 0
\\[6pt]
-2  \partial_j \mathcal{A}^{c}
& 0 &
i \, \mathcal{A}^{c} 
\\[6pt]
0 & -i \, \mathcal{A}^{c}   & 0 
\end{pmatrix} \, , \quad \mathbb{D}^{(2)} = f_{ace}f_{bde} 
    \begin{pmatrix}
        \mathcal{A}^c \mathcal{A}^d \delta_{ij} & 0 & 0 \\
        0 & 0 & 0 \\
        0 & 0 & 0
    \end{pmatrix} \, .
\end{equation}
The entries of this form have different scaling dimensions. As explained in Sec. \ref{sec:formulation}, we remove this mismatch by multiplying $\mathbb{D}$ on the right by the background-independent operator
\begin{equation}
    \mathbb{R} = \begin{pmatrix}
   \delta_{ab} \delta_{ij} & 0 & 0 \\
    0 &  - \xi \Delta \delta_{ab} & -\omega \delta_{ab} \\ 
    0 &  \omega \delta_{ab} & -\Delta \delta_{ab}
    \end{pmatrix} \, .
\end{equation}
Since $\mathbb{R}$ is background-independent, the effective action is unaffected,
\begin{equation}
    \Delta \Gamma \Big|_{\rm fields} = \frac{1}{2}\log \det \mathbb{D} = \frac{1}{2}\log \det \mathbb{D} \mathbb{R} +\text{const} \, . 
\end{equation}
The free part of $\mathbb{D}$ is then given by 
\begin{equation}
    \mathbb{D}^{(0)} \mathbb{R} = \mathbb{d}_{\parallel} \times \mathbb{1} + (\lambda-\xi) \Delta^2 \times \mathbb{\Pi} \, ,
\end{equation}
where
\begin{equation} \label{eq:oneandpi}
    \mathbb{1}=\begin{pmatrix}
        \delta_{ij} & 0 & 0 \\
        0 & 1 & 0 \\
        0 & 0 & 1
    \end{pmatrix} \delta_{ab} \, , \quad \mathbb{\Pi}=\begin{pmatrix}
        \mathbb{P}_{ij} & 0 & 0 \\
        0 & 0 & 0 \\
        0 & 0 & 0
    \end{pmatrix} \delta_{ab}\, ,
\end{equation}
with $\mathbb{P}_{ij}$ the transverse differential projector $
\mathbb{P}^{(T)}$ 
\eqref{vecproj} written in the coordinate space:
\begin{equation} \label{eq:PandL}
    \mathbb{P}_{ij} = \delta_{ij} - \frac{\partial_i \partial_j}{\Delta} \, .
\end{equation}
The 
matrix $\mathbb{R}$ also multiplies $\mathbb{D}^{(1,2)}$. Explicitly, the matrix $\mathbb{D}^{(1)}\mathbb{R}$ is given by 
\begin{equation}
\label{eq:D1R}
\mathbb{D}^{(1)} \mathbb{R}= f_{abc}\begin{pmatrix}
2 i\omega \mathcal{A}^{c} \, \delta_{ij}\,   &
-2\xi 
 \partial_i \mathcal{A}^{c} \Delta
& -2\omega \partial_i \mathcal{A}^{c} 
\\[6pt]
-2  \partial_j \mathcal{A}^{c}
& i\omega \mathcal{A}^{c} &
-i\,\mathcal{A}^{c}  \,\Delta
\\[6pt]
0 &  i\xi\,\mathcal{A}^{c}  \,\Delta & i\omega \mathcal{A}^{c} 
\end{pmatrix} \, ,
\end{equation}
with $\mathbb{D}^{(2)} \mathbb{R} = \mathbb{D}^{(2)}$. In the following all the $\mathbb{D}^{(0,1,2)}$'s are understood to be $\mathbb{D}^{(0,1,2)} \mathbb{R}$.

Combining the trace-log \eqref{eq:kinetic-trlog}, its proper-time representation \eqref{eq:TrLogD}, the Dyson kernel \eqref{eq:K2} and the formula for the spatial trace
\begin{equation}
\label{eq:appFourierTrace}
     \text{tr}\, \mathcal{O}\left[i \omega, \partial_i \right] e^{-s \mathbb{D}^{(0)}} \delta(\mathbf{x}-\mathbf{x}')\Bigr|_{\mathbf{x}' \rightarrow \mathbf{x}}
     =  \int \frac{d^4p}{(2 \pi)^4}  \, \text{tr}\,\mathcal{O} \big[i \omega, i p_i \big] e^{-s \mathbb{D}^{(0)}[i \omega, i p_i]} \, ,
\end{equation}
gives
\begin{equation}
   \Delta \Gamma \Big|_{\text{fields}} = \Delta \Gamma^{(2)} + \Delta \Gamma^{(1,1)} \, ,
\end{equation}
where for the first term using the cyclicity we obtain
\begin{equation} \label{eq:Gamma2zero}
    \Delta\Gamma^{(2)}
    =\frac{1}{2}\int_0^\infty ds\int\frac{d\omega}{2\pi}
      \int_{\mathbf{x},\tau}\operatorname{tr}\bigl(\mathbb D^{(2)}e^{-s\mathbb D^{(0)}}\bigr) \propto
      \int_{\mathbf{x},\tau}\mathcal A^a\mathcal A^a
      \underbrace{\int\frac{d^dp}{(2\pi)^d}\frac{1}{p^2}}_{0\ \text{in dimensional regularization}}=0 \, .
\end{equation}
This is expected on dimensional grounds since, as discussed in~Sec.\ref{sec:formulation} we could only get terms with no derivatives acting on the background. 

The term with two insertions of $\mathbb{D}^{(1)}$ after using
\begin{align}
    e^{-s \mathbb{D}^{(0)}} = e^{-s\mathbb{d}_{\parallel}} \times \mathbb{1} + \mathbb{F}(s)  \times \mathbb{\Pi}  \, ,  
\end{align}
with 
\begin{equation}
    \mathbb{F}(s)  \equiv \left( e^{-s\mathbb{d}_{\perp}}-e^{-s\mathbb{d}_{\parallel}} \right) \, ,
\end{equation}
gives
\begin{align}
\label{eq:KDyson}
     \Delta \Gamma^{(1,1)} = - \frac{1}{2}\int \frac{ds}{s} \int \frac{d \omega}{2 \pi} \int^s_{0} ds' \int_0^{s'} ds'' \left[ \int_{\mathbf{x},\tau} \text{tr } \mathbb{D}^{(1)} e^{-t \mathbb{d}_{\parallel}} \mathbb{D}^{(1)}e^{-u \mathbb{d}_{\parallel}} + F \right]  \, .
\end{align}
Here $t=s'-s''$ and  $u=s-t$. The projector-dependent part is
\begin{equation}
    F = \int_{\mathbf{x},\tau} \, \text{tr} \, \left( \mathbb{D}^{(1)} e^{-t \mathbb{d}_{\parallel}} \mathbb{D}^{(1)} \mathbb{F}(u) \mathbb{\Pi} + \mathbb{D}^{(1)}\mathbb{F}(t) \mathbb{\Pi}  \mathbb{D}^{(1)} e^{-u \mathbb{d}_{\parallel}} 
    + \mathbb{D}^{(1)}\mathbb{F}(t) \mathbb{\Pi} \mathbb{D}^{(1)} \mathbb{F}(u) \mathbb{\Pi} \right) \, .
\end{equation}
The first term in the square bracket is straightforward to deal with using \eqref{eq:commutatorformula}. The $F$-term requires care. First, we split it into two parts, $F_1$ and $F_2$. We compute the first term in \eqref{eq:KDyson} directly using commutator expansion \eqref{eq:commutatorformula}. The $F$-term further requires the formula
\begin{equation}
\label{eq:commuteinverse}
    \left[\frac{1}{\Delta}, V\right] = - [\Delta, V] \frac{1}{\Delta^2} + [\Delta, [\Delta, V]] \frac{1}{\Delta^3} - [\Delta,[\Delta, [\Delta, V]]] \frac{1}{\Delta^4} + \dots\, .
\end{equation}
We further use the identity, through two background derivatives,
\begin{align*}
    &\int_{\mathbf{x},\tau}\operatorname{tr}\bigl(
      \mathcal A^e\mathbb F(t)\mathbb P_{ij}
      \mathcal A^e\mathbb F(u)\mathbb P_{ji}\bigr)\\
    &\quad\simeq\int_{\mathbf{x},\tau}\operatorname{tr}\left(
      3\mathcal A^e\mathbb F(t)\mathcal A^e\mathbb F(u)
      +(\partial_i\mathcal A^e)(\partial_j\mathcal A^e)
      \mathbb P_{ij}\frac{\mathbb F(t)\mathbb F(u)}{\Delta}\right) \, .
\end{align*}
Matrix multiplication and this identity give
\begin{align}
\label{eq:F1F2}
     &F = C_2\int_{\mathbf{x},\tau}\text{tr}\,\Bigl\{12\omega^2\Bigl[
    \mathcal{A}^e e^{-t\mathbb{d}_\perp} \mathcal{A}^e e^{-u\mathbb{d}_\perp}
    -\mathcal{A}^e e^{-t\mathbb{d}_\parallel} \mathcal{A}^e e^{-u\mathbb{d}_\parallel}
  \Bigr]
  \notag\\[6pt]
  &+ 4\omega^2 \mathbb{P}_{ij}(\partial_i\mathcal{A}^e)(\partial_j\mathcal{A}^e)
  \frac{\mathbb{F}(t) \mathbb{F}(u)}{\Delta}
  - 4\xi \mathbb{P}_{ij}(\partial_i\mathcal{A}^e)(\partial_j\mathcal{A}^e)
  \Bigl[\mathbb{F}(t) \Delta e^{-u\mathbb{d}_\parallel}
        +\Delta e^{-t\mathbb{d}_\parallel} \mathbb{F}(u)\Bigr]\Bigr\} \, ,
\end{align}
where we still have to apply the commutator formula \eqref{eq:commutatorformula} to the terms in the first line. After doing so, the final field contribution is 
\begin{equation}
\label{eq:F1plusF2}
    \Delta \Gamma \Big|_{\text{fields, div}} = \Delta \Gamma^{(1,1)}_{\rm div} = -\frac{1}{2} \Bigg[\frac{C_2}{64 \pi^2 \sqrt{\xi}} +\frac{6C_2}{256 \pi^2} \left(\frac{1}{\sqrt{\lambda}} - \frac{1}{\sqrt{\xi}} \right) \Bigg] (\partial_i\mathcal{A}^a) (\partial_i\mathcal{A}^a) \int \frac{ds}{s}\, ,
\end{equation}
where the first term comes from the first term in \eqref{eq:KDyson} and the second is the $F$-contribution in \eqref{eq:F1F2}. 

Next we compute the ghost contribution in \eqref{eq:kinetic-trlog}. We have
\begin{equation}
    \mathbb{B} = \mathbb{B}^{(0)} + \mathbb{B}^{(1)} + \mathbb{B}^{(2)}
\end{equation}
with 
\begin{equation}
    \mathbb{B}^{(0)}_{ab} = \delta_{ab} \mathbb{d}_{\parallel} \, , \quad \mathbb{B}^{(1)}_{ab} = 2 i \omega f_{abc} \mathcal{A}^{c} \, , \quad \mathbb{B}^{(2)}_{ab} = f_{acd}f_{bce} \mathcal{A}^{d} \mathcal{A}^{e} \, .
\end{equation}
This has trivial matrix structure, so there is no need to perform extra manipulations. Since $\mathbb{B}^{(2)}_{ab}$ has no derivatives of the background, it does not contribute, and we only need the second-order term in the Dyson series. The result is 
\begin{equation}
\label{ghpart}
    \Delta \Gamma_{\text{ghosts, div}}  = \frac{1}{2} \times\frac{-C_2}{8 (4\pi)^2 \sqrt{\lambda}} \times \Big(0+\frac{\sqrt{\lambda}}{\sqrt{\xi}} \Big) \partial_i \mathcal{A}^a \partial_i \mathcal{A}^a\times \int \frac{d s}{s}\, .
\end{equation}
Combining the two pieces \eqref{eq:F1plusF2} and \eqref{ghpart} we observe the cancellation of the gauge dependence. After the identification
\begin{equation}
\label{eq:identification}
    \int \frac{ds}{s} = \ln \frac{\Lambda^4_{\text{UV}}}{k^4_*} \, = 2 \ln L^2 \, ,
\end{equation}
the final result \eqref{eq:Gammakin} from the main text follows.

\subsection{Potential Part}
\label{app:dyson-potential}
Here we compute the traces in \eqref{eq:Trln}:
\be
\label{eq:Trlnapp}
\Delta \Gamma [ A_i] = \frac12 {\rm Tr}\ln\mathbb{D} - \frac12 {\rm Tr}\ln\left(- \delta^{ab}\p_\tau^2 + \xi\delta^{ab}( D^2)^2\right) \, .
\ee
with $\mathbb{D}$ given by \eqref{eq:DwithE}. The argument of Sec.~\ref{sec:Sylvester} shows that the second term is zero in dimensional regularization. We can also demonstrate that it is zero explicitly from the cancellation of various terms in the perturbative Dyson expansion of the trace. Without loss of generality set $\xi=1$ and extract the background-independent part of the operator $D^2$,
\[
    -D^2 = -\Delta + V \, , 
\]
and write for the Fourier-transformed operator in the second trace
\begin{equation}
    \omega^2 + (D^2)^2 = \mathbb{d}_{\parallel} - \{\Delta,V\} + V^2 \, ,
\end{equation}
with $\mathbb{d}_{\parallel}$ from \eqref{eq:smallds}. We can skip the step with introducing the Schwinger parameter and expand the logarithm directly:
\begin{align} \label{eq:trlogexpanded}
    \operatorname{Tr} \ln(\omega^2 + (D^2)^2)
    =& \operatorname{Tr} \ln \mathbb{d}_\parallel
       -\operatorname{Tr}_4\bigl(\mathbb{d}^{-1}_\parallel\{\Delta,V\}\bigr)
       + \operatorname{Tr} (\mathbb{d}^{-1}_\parallel V^2) \\
       &- \frac{1}{2}\operatorname{Tr}
       \bigl(\mathbb{d}^{-1}_\parallel \{\Delta ,V\} \mathbb{d}^{-1}_\parallel\{\Delta,V\}\bigr) + O(V^3) \, .
\end{align}
The first term does not depend on the background and can be discarded. Below, the part of the trace that is the integral over frequencies will be the most important one. To avoid the clutter from the explicit momentum integration we can use the discrete notation and write out the traces in the Eigenbasis of $\Delta$: $\Delta | a \rangle = a | a \rangle$.  For the linear in $V$ term, introducing the Green's function for $\mathbb{d}_{\parallel}$, $G_a = (\omega^2 + a^2)^{-1}$, and using the $\omega$-independence of $V$'s, we have
\begin{align*}
    -\int\frac{d\omega}{2\pi}\,
    \operatorname{Tr}_4\bigl(\mathbb{d}^{-1}_\parallel\{\Delta,V\}\bigr)
    &= -2\sum_a a V_{aa}\int\frac{d\omega}{2\pi}\,G_a \\
    &= -2\sum_a a V_{aa}\frac{1}{2|a|}
     = \sum_a V_{aa} = \operatorname{Tr}_4 V \, ,
\end{align*}
where we have assumed $a<0$. The part of $V$ linear in $A_i^a$ has zero color trace. The remaining quadratic term is a local contact term that vanishes in dimensional regularization (writing out the trace as a momentum integral),
\[
    \operatorname{Tr}_4 V \propto \int_{\mathbf x}A_i^aA_i^a
    \underbrace{\int \frac{d^d p}{(2 \pi)^d}}_{0\ \text{in dimensional regularization}} = 0 \, .
\]
The quadratic part of \eqref{eq:trlogexpanded} is proportional to
\begin{equation}
    \int \frac{d\omega}{2 \pi}\sum_{a,b} V_{ab} V_{ba}\left[
      \underbrace{\frac{G_a + G_b}{2}}_{V^2\ \text{insertion}}
      -\underbrace{\frac{(a+b)^2}{2}G_a G_b}_{\text{two }\{H_0,V\}\ \text{insertions}}
      \right] \, .
\end{equation}
Since $V$'s do not depend on $\omega$ we can easily integrate over frequencies and get a zero. A similar cancellation happens for the higher order terms in $V$.

We expand the vector operator in powers of the spatial background,
\begin{equation}
    \mathbb{D} = \mathbb{D}^{(0)} + \mathbb{D}^{(1)} + \mathbb{D}^{(2)} + \mathbb{D}^{(3)} + \dots \, ,
\end{equation}
where $\mathbb{D}^{(n)}$ contains $n$ powers of $A_i^a$. The free part is diagonal in color indices,
\begin{equation}
    \mathbb{D}^{(0)\,ab}_{ij}
    =\delta^{ab}\left(\mathbb d_\perp\mathbb P_{ij}+\mathbb d_\parallel\mathbb L_{ij}\right) \, ,
\end{equation}
with scalar operators defined in \eqref{eq:Dzero},
the projector $\mathbb{P}_{ij}$ defined in \eqref{eq:PandL}
and $\mathbb{L}_{ij} \equiv \delta_{ij}-\mathbb{P}_{ij}$ is the $\mathbb{P}^{(L)}$ from \eqref{vecproj} in the coordinate space. 
The precise formulae for $\mathbb{D}^{(1,2,3)}$ are long and we do not display them. Since $\mathbb{D}$ has scaling dimension four, $\mathbb{D}^{(1)}$ contains at most three derivatives, $\mathbb{D}^{(2)}$ at most two, and $\mathbb{D}^{(3)}$ at most one.  The quadratic (in powers of the background) divergence fixes the coefficient of $(D_iF_{ik})^a(D_jF_{jk})^a$. The remaining cubic divergence fixes that of $f^{abc}F_{ij}^aF_{jk}^bF_{ki}^c$, which has no quadratic part. 
\begin{equation}
    \Delta \Gamma = \Delta \Gamma\Big|^{(A_i^a)^2} + \Delta \Gamma\Big|^{(A_i^a)^3}
\end{equation}
We compute the two terms separately. The quadratic terms have the form,
\begin{equation}
    \Delta \Gamma\Big|^{(A_i^a)^2} = \Delta \Gamma^{(2)} + \Delta \Gamma^{(1,1)} \, .
\end{equation}
The first term $\Delta \Gamma^{(2)}$ is zero by the same argument \eqref{eq:Gamma2zero}. For the second contribution $\Delta \Gamma^{(1,1)}$ we have 
\begin{align}
\label{eq:fish}
   \Delta \Gamma^{(1,1)} &= -\frac{1}{2}\int\frac{ds}{s}\int \frac{d \omega}{2 \pi}\int^s_{0} ds' \int_0^{s'} ds'' \int_{\mathbf{x},\tau} \text{tr} \, \mathbb{D}^{(1)} e^{-t \mathbb{D}^{(0)}} \mathbb{D}^{(1)} e^{t \mathbb{D}^{(0)}} e^{-s \mathbb{D}^{(0)}} = \nonumber \\
    &-\frac{1}{2}\int\frac{ds}{s}\int \frac{d \omega}{2 \pi}\int^s_{0} ds' \int_0^{s'} ds'' \int_{\mathbf{x},\tau} \text{tr} \, \mathbb{D}^{(1)} \Big\{ e^{-t \mathbb{d}_{\perp}} \mathbb{P}\mathbb{D}^{(1)}\mathbb{P} e^{t \mathbb{d}_{\perp}} e^{-s \mathbb{d}_{\perp}} \nonumber \\
    &+ e^{-t \mathbb{d}_{\parallel}} \mathbb{L}\mathbb{D}^{(1)}\mathbb{L} e^{t \mathbb{d}_{\parallel}} e^{-s \mathbb{d}_{\parallel}} + e^{-t \mathbb{d}_{\perp}} \mathbb{P}\mathbb{D}^{(1)}\mathbb{L} e^{t \mathbb{d}_{\parallel}} e^{-s \mathbb{d}_{\parallel}} + e^{-t \mathbb{d}_{\parallel}} \mathbb{L}\mathbb{D}^{(1)}\mathbb{P} e^{t \mathbb{d}_{\perp}} e^{-s \mathbb{d}_{\perp}} \Big\} \, ,
\end{align}
with 
\begin{equation}
\label{eq:SchwingerT}
    t \equiv s'-s'' \, .
\end{equation}
We compute the first two terms perturbatively in the derivatives of the background, using the commutator expansion \eqref{eq:commutatorformula}. Each commutator brings at least one extra derivative acting on the background, and so we need to expand up to \textit{fourth} order in $t$. 
Since $\mathbb{d}_\perp$ and $\mathbb{d}_\parallel$ commute, we can write
\begin{equation}
    e^{-t \mathbb{d}_{\perp}} \mathbb{P}\mathbb{D}^{(1)}\mathbb{L} e^{t \mathbb{d}_{\parallel}} e^{-s \mathbb{d}_{\parallel}} = e^{-t \mathbb{d}_{\perp}} \mathbb{P}\mathbb{D}^{(1)}\mathbb{L} e^{t \mathbb{d}_{\perp}}e^{(t-s) \mathbb{d}_{\parallel}} e^{-t \mathbb{d}_{\perp}} \, ,
\end{equation}
and
\begin{equation}
    e^{-t \mathbb{d}_{\parallel}} \mathbb{L}\mathbb{D}^{(1)}\mathbb{P} e^{t \mathbb{d}_{\perp}} e^{-s \mathbb{d}_{\perp}} = e^{-t \mathbb{d}_{\parallel}} \mathbb{L}\mathbb{D}^{(1)}\mathbb{P} e^{t \mathbb{d}_{\parallel}} e^{(t-s) \mathbb{d}_{\perp}} e^{-t \mathbb{d}_{\parallel}} \, ,
\end{equation}
and then again use the expansion \eqref{eq:commutatorformula} and \eqref{eq:commuteinverse}.
One should remember that the derivatives inside the leftmost $\mathbb{D}^{(1)}$ in \eqref{eq:fish} still act both on the result of the commutations \textit{and} on the $\delta$-function. After differentiation we get the expression of the same type as $\Delta \Gamma^{(2)}$. We then go to Fourier space as in \eqref{eq:appFourierTrace} and compute all the integrals.
The final result is
\begin{equation}
\label{eq:EffActionQuad}
    \Delta \Gamma \Bigr|^{(A_i^a)^2}_{\text{div}} = C^{(2)} \left(\Delta A^{a}_i \Delta A^a_i -\partial_k \partial_i A^a_i \partial_k \partial_j A_j^a \right) \times \int \frac{ds}{s}  \, ,
\end{equation}
with $C^{(2)}$ given by
\begin{equation}
    C^{(2)} = -\frac{C_2}{48 (4\pi)^2 \lambda^{3/2}}\left(35 \lambda^2 + 6 \lambda \kappa + \kappa^2 \right) \, ,
\end{equation}
where $C_2$ is the quadratic Casimir in the adjoint representation. 

To obtain the cubic terms in the effective action, we continue the Dyson series to third order. We find
\begin{align}
\label{eq:IntegralKcubic}
    &K \Bigr|_{\mathbf{x}' \rightarrow \mathbf{x}}^{(A_i^a)^3}=- \int_{0}^s ds' \, e^{-(s-s') \mathbb{D}^{(0)}} \mathbb{D}^{(3)} e^{-s' \mathbb{D}^{(0)}} \delta(\mathbf{x}-\mathbf{x}') \Bigr|_{\mathbf{x}' \rightarrow \mathbf{x}} \nonumber \\
    + &\int^s_{0} ds'\int_{0}^{s'} ds'' \, e^{-(s-s')\mathbb D^{(0)}}
    \Bigl(\mathbb D^{(2)}e^{-(s'-s'')\mathbb D^{(0)}}\mathbb D^{(1)}
    +\mathbb D^{(1)}e^{-(s'-s'')\mathbb D^{(0)}}\mathbb D^{(2)}\Bigr)
    e^{-s''\mathbb D^{(0)}}\delta(\mathbf{x}-\mathbf{x}')\Bigr|_{\mathbf{x}'\rightarrow\mathbf{x}} \nonumber \\
     &- \int^s_{0} ds'\int_{0}^{s'} ds''\int_{0}^{s''} ds''' \, e^{-(s-s')\Dzero}\,\Done\,e^{-(s'-s'')\Dzero}\,\Done\,e^{-(s''-s''')\Dzero}\,\Done\nonumber\\
     &\qquad\qquad\times e^{-s'''\Dzero} \delta(\mathbf{x}-\mathbf{x}')\Bigr|_{\mathbf{x}' \rightarrow \mathbf{x}} \, ,
\end{align}
with, correspondingly
\begin{equation}
    \Delta \Gamma\Big|^{(A^a_i)^3} = \Delta \Gamma^{(3)} + \Delta \Gamma^{(2,1)} + \Delta \Gamma^{(1,1,1)} \, .
\end{equation}
Same argument as for $\Delta \Gamma^{(2)}$ shows that 
\begin{equation}
    \Delta \Gamma^{(3)} = 0 \, .
\end{equation}
Proceeding as before, and in particular using the identity, 
\begin{equation}
    f^{acb}f^{bde}f^{efa} = - \frac{C_2 (G)}{2} f^{cdf} \, ,
\end{equation}
we arrive at the \textit{gauge-parameter-independent} cubic action. To compute the commutators and matrix traces we use Mathematica/xAct. The end result is
\begin{align}
\label{eq:EffActionCubic}
  \Delta \Gamma \Bigr|^{(A_i^a)^3}_{\text{div}} &=   \frac{C_2}{(4 \pi)^2 \lambda^{5/2}} \Biggr\{ \frac{35}{24} \left(T_1 + 3 T_2 - 2 T_3 - 2 T_4 \right) \lambda^3 + \frac{1}{4} \left(5 T_1 + 15 T_2 - 2 T_3 - 14 T_4 - 4 T_5 \right) \lambda^2 \kappa \nonumber \\
    &+\frac{1}{48} \left(5 T_1 + 15 T_2 - 4 T_3 - 13 T_4 - 3 T_5 \right) \lambda \kappa^2 -\frac{1}{32} \left(T_1 + 3 T_2 -3 T_4 -  T_5 \right) \kappa^3 \Biggr\}\times 2\ln L^2\, ,
\end{align}
with contractions $T_i$ defined by
\begin{align}
    &T_1 = f_{abc} A_i^a \partial_{i} A_j^b \partial_j \partial_k A_k^c  \, , \quad 
    T_2 = f_{abc} A_i^a \partial_{j} A_i^b \partial_k \partial_k A_j^c  \, , \quad 
    T_3 = f_{abc} A_i^a \partial_{k} A_j^b \partial_i \partial_k A_j^c  \, , \nonumber\\
    &T_4 = f_{abc} A_i^a \partial_{k} A_j^b \partial_j \partial_k A_i^c  \, , \quad
    T_5 = f_{abc} A_i^a \partial_{j} A_k^b \partial_j \partial_k A_i^c \, .
\end{align}
The $T_i$ do not need to be separately gauge invariant. Gauge invariance only requires cancellation between the nonlinear variation of the quadratic action and the linear variation of the cubic action. Using this and combining the cubic action \eqref{eq:EffActionCubic} with the quadratic one \eqref{eq:EffActionQuad} one reconstructs the gauge invariants and obtains \eqref{ctnu}.

\section{Sylvester method}
\label{app:sylvester}

\subsection{Construction of the operator  $\mathbb{Q}^{(a)}$}
\label{sec:sylvester-perturbative-scheme}

The operator $\mathbb{Q}^{(a)}$ in \eqref{Qaeq} at each order $a\geq 2$ is constructed as follows:
\begin{enumerate}
 \item Take the part of $\mathbb{Y}^{(a)}$ of order exactly $a$. we denote it as $\mathbb{Y}_a^{(a)}$.
  \item Replace the covariant derivatives acting on the fluctuations by momenta, $D_i \mapsto ip_i$, to obtain the c-matrix symbol $\mathbb{Y}_a^{(a)}({\bf p})$.
  \item Solve the corresponding Sylvester equation
  \be
  \mathbb{Q}^{(a)}({\bf p}) \mathbb{Q}({\bf p})+\mathbb{Q}({\bf p})\mathbb{Q}^{(a)}({\bf p})=\mathbb{Y}_a^{(a)}({\bf p})\;,
  \ee
where $\mathbb{Q}(\mathbf{p})$ is the principal symbol of the square-root operator \eqref{eq:prinicpal}. This gives a matrix:
\be
\mathbb{Q}^{(a)}({\bf p})={\rm Syl}[\mathbb{Y}_a^{(a)}({\bf p})]\,.
\ee
  \item Convert back to covariant derivatives in canonical order (see the definition below).
  \item Build the expressions $\mathbb{Q}^{(0)}\mathbb{Q}^{(a)}+\mathbb{Q}^{(a)}\mathbb{Q}^{(0)}$ and bring them to canonical form; this reproduces $\mathbb{Y}_a^{(a)}$ up to higher-order terms. Subtract it from $\mathbb{Y}^{(a)}$ to define $\mathbb{Z}^{(a+1)}$.
  \item Build products $\mathbb{Q}^{(b)}\mathbb{Q}^{(c)}$ with $b,c\leq a$ and $b+c\leq a+1$, 
  canonically order them, and subtract from $\mathbb{Z}^{(a+1)}$ to define $\mathbb{Y}^{(a+1)}$.
\end{enumerate}
Now the step can be repeated to construct $\mathbb{Q}^{(a+1)}$.\\

The canonicalization procedure:
\begin{itemize}
 \item Commute all Laplacians through coefficient functions and derivatives to the right, collapsing multiple Laplacians into a single power of Laplacian.
  \item   Move all covariant derivatives contracted with the field fluctuations $a_i^a$ to the right until they hit the Laplacian.
  \item Order remaining derivatives, including those acting on background fields, using the "SortCovDs" command in the {\it xAct} package.
  \item 
  Iterate the procedure until it converges. 
\end{itemize}

\subsection{Coincidence limits for UFTs}
\label{sec:universal-functional-traces}

The list of UFTs for operator $\sqrt{\mathbb{E}}$ ordered by the background dimensionality reads: 
\begin{align}
&{\cal R}^0: 
 \quad D_iD_j\delta(\mathbf{x} - \mathbf{x}')|_{\bf{x}=\bf{x}'}, \label{UFT0} \\
&{\cal R}: \quad (-D^2)^0\delta(\mathbf{x} - \mathbf{x}')|_{\bf{x}=\bf{x}'}, \quad D_i D_j \frac1{(-D^2)}\delta(\mathbf{x} - \mathbf{x}')|_{\bf{x}=\bf{x}'},  \label{UFT1} \\
&{D\cal R}: \quad D_i \frac1{(-D^2)}\delta(\mathbf{x} - \mathbf{x}')|_{\bf{x}=\bf{x}'}, \quad D_iD_jD_k\frac1{(-D^2)^2}\delta(\mathbf{x} - \mathbf{x}')|_{\bf{x}=\bf{x}'},   \label{UFT32} \\
&{\cal R}^2: \quad 
D^{2k}\frac1{(-D^2)^{k+1}}\delta(\mathbf{x} - \mathbf{x}')|_{\bf{x}=\bf{x}'}, \quad k=0,1,2,  \label{UFT2} \\
&{\cal R}^3: \quad D^{2k}\frac1{(-D^2)^{k+2}}\delta(\mathbf{x} - \mathbf{x}')|_{\bf{x}=\bf{x}'}, \quad k=0,1,2,3.  \label{UFT3}
\end{align}
Note that all traces in \eqref{UFT0} and the first trace in  \eqref{UFT1} are local and therefore they will not contribute to the divergent part 
of the one-loop effective action.

Some of the relevant coincidence limits of Gilkey--Seely coefficients are \cite{Scholarpedia} 
\begin{align}
\hat{a}_0\Big|_{y=x} &= \hat{1}, \quad 
D_i D_j \hat{a}_0\Big|_{y=x} 
= \frac12 \hat{{\cal R}}_{ij} ,\quad
D_i D_j D_k \hat{a}_0\Big|_{y=x} 
= \frac23 D_{(i}\hat{{\cal R}}_{j)k} ,
\\ 
D_i \hat{a}_1\Big|_{y=x} &= -\frac16 D^j \hat{{\cal R}}_{ji}, \quad
D_i D_j \hat{a}_0\Big|_{y=x} = 
\frac16 D_{(i}D^k\hat{{\cal R}}_{j)k}
-\frac16 \hat{{\cal R}}_{k(i} \hat{{\cal R}}_{j)}^{\:\:\:k} 
\\
\hat{a}_2\Big|_{y=x} &= \frac1{12}  \hat{{\cal R}}^{ij}\hat{{\cal R}}_{ij}.
\end{align}
The bundle curvature $\hat{{\cal R}}_{ij}$ is defined through the commutator of covariant derivatives acting on a field $\varphi$
\be
[D_i,D_j] \varphi = \hat{{\cal R}}_{ij} \varphi.
\ee
For the field in the adjoint representation we have
\be
[D_i,D_j] \varphi^a =  f^{abc} F^b_{ij}\varphi^c.
\ee
Therefore the bundle curvature is
\be
\hat{\cal R}_{ij} \equiv {\cal R}^{a}_{\:\: b\,ij} =  f^{acb} F_{ij}^c .
\ee
An example of explicit expression for one of the UFTs computed with eq.~\eqref{UFT} is
\be
\begin{split}
D_{i} D_{j} \frac1{(-D^2)}\hat{\delta}(x,y)\Big|^{\rm div}_{y=x}
=  \frac1{16\pi^2}\ln L^2 \left( D_i D_j \hat{a}_1(x,y) - \frac12 \delta_{ij}   \hat{a}_2(x,y)   \right)\Big|_{y=x}, 
\end{split}
\ee
where $\ln L^2= \int_0^\infty \frac{ds_2}{s_2}$ and the lower index of the parameter $s_2$ stands for its dimensionality $[s_2]=-2$.\footnote{  Note that parameter $s$ from Sec.\ref{sec:Dyson} is not the same as $s_2$ as long as it has different dimensionality. } 
This dimensionality can be read off from the definition of the proper time integral in \eqref{UFT}.

 \section{Analytic solution of the RG flow}
\label{app:beta-solutions}

Away from the fixed values \eqref{eq:fixedrho}, the RG equation for $\rho$ following from \eqref{eq:betarho} can be integrated to produce
\begin{equation} \label{eq:app-implicit-varrho}
        I(\varrho)-I(\varrho_0)=\mu-\mu_0 \, ,
\end{equation}
with
\begin{equation} \label{eq:app-I-varrho}
        I(\varrho)=
        6\log|\varrho|
        -\frac{12}{19}\log|\varrho+2|
        -\frac{102}{19}\log\left|\varrho-\frac{4}{17}\right| \, ,
\end{equation}
This implicit form is more useful than writing the inverse explicitly.  It also makes clear that a fixed value of $\varrho$ is reached only at infinite RG time, unless the trajectory starts on that invariant ray.

Using \(\varrho\) as the running variable gives the remaining couplings
parametrically.  Dividing the equations for \(\log\eta\) and
\(\log\mathcal{G}\) by the equation for $\log \rho$, one finds
\begin{align*}
 \frac{d\log\eta}{d\varrho}
 &=
 -4\,\frac{\varrho^2+6\varrho+26}
        {\varrho(\varrho+2)(4-17\varrho)}
 =
 -\frac{13}{\varrho}
 +\frac{18}{19}\frac1{\varrho+2}
 +\frac{3969}{323}\frac1{\varrho-4/17} \, ,\\
 \frac{d\log\mathcal{G}}{d\varrho}
 &=
 -4\,\frac{\varrho^2+6\varrho+44}
        {\varrho(\varrho+2)(4-17\varrho)}
 =
 -\frac{22}{\varrho}
 +\frac{36}{19}\frac1{\varrho+2}
 +\frac{6570}{323}\frac1{\varrho-4/17} \, .
\end{align*}
Integrating these expressions between some initial value \(\varrho_0\) and \(\varrho\) gives
\begin{align}
 \frac{\eta(\varrho)}{\eta(\varrho_0)}
 &=
 \left|\frac{\varrho}{\varrho_0}\right|^{-13}
 \left|\frac{\varrho+2}{\varrho_0+2}\right|^{18/19}
 \left|\frac{\varrho-4/17}{\varrho_0-4/17}\right|^{3969/323} \, ,
        \label{eq:app-lambdaH-varrho}\\
 \frac{\mathcal{G}(\varrho)}{\mathcal{G}(\varrho_0)}
 &=
 \left|\frac{\varrho}{\varrho_0}\right|^{-22}
 \left|\frac{\varrho+2}{\varrho_0+2}\right|^{36/19}
 \left|\frac{\varrho-4/17}{\varrho_0-4/17}\right|^{6570/323} \, .
        \label{eq:app-calG-varrho}
\end{align}
Equations \eqref{eq:app-implicit-varrho}--\eqref{eq:app-calG-varrho} give the
generic trajectory in closed parametric form.

\printbibliography[heading=bibintoc]


\end{document}